\documentclass[12pt]{article}

\usepackage{amsmath,amssymb,amsthm,mathtools}
\mathtoolsset{showonlyrefs}
\usepackage{eurosym}
\usepackage[margin=1in]{geometry}
\usepackage{setspace}
\usepackage{graphicx}
\usepackage{booktabs}
\usepackage{multirow}
\usepackage{array}
\usepackage{enumitem}
\setlist[enumerate]{itemsep=0pt, topsep=2pt}
\usepackage{tikz}
\usepackage{pgfplots}
\usepackage{subcaption}
\usepackage{hyperref}
\usepackage{natbib}
\usepackage{tcolorbox}
\usepackage[T1]{fontenc}
\usepackage[utf8]{inputenc}
\usepackage{lmodern}
\usepackage{placeins}

\numberwithin{equation}{section}

\usetikzlibrary{arrows.meta,positioning,calc,fit,matrix}
\pgfplotsset{compat=1.18}

\hypersetup{
  pdftitle={Tariff Propagation and Strategic Trade Policy in Multimarket Networks},
  pdfauthor={Alba Ochoa and Norma Olaizola},
  colorlinks=true,
  linkcolor=blue,
  citecolor=blue,
  urlcolor=blue
}

\bibpunct{(}{)}{;}{a}{,}{,}

\allowdisplaybreaks

\newtheoremstyle{examplestyle}
  {6pt}    
  {6pt}    
  {\normalfont} 
  {}       
  {\bfseries} 
  {.}      
  {0.5em}  
  {}       

\theoremstyle{examplestyle}
\newtheorem{example}{Example}

\usepackage{etoolbox}
\AtEndEnvironment{example}{\qed}
\newcommand{\qedblack}{{\unskip\nobreak\hfil\penalty50\hskip1em\null\nobreak\hfil$\blacksquare$\parfillskip=0pt\finalhyphendemerits=0\par}}

\theoremstyle{plain}
\newtheorem{proposition}{Proposition}

\newtheorem{lemma}{Lemma}

\theoremstyle{definition}

\theoremstyle{remark}

\usepackage{bm}

\newcommand{\Fset}{\mathcal{F}}
\newcommand{\Mset}{\mathcal{M}}

\newcommand{\qvec}{\mathbf{q}}
\newcommand{\avec}{\boldsymbol{\alpha}}

\begin{document}

\title{\textbf{Tariff Propagation and Trade Policy\\ in Multimarket Networks}}

\author{
Alba Ochoa\thanks{
University of the Basque Country UPV/EHU;
albaochoaiturralde@gmail.com}
\and
Norma Olaizola\thanks{
Corresponding author. Department of Economic Analysis,
University of the Basque Country UPV/EHU;
norma.olaizola@ehu.es}
}

\date{\vspace{-1.5ex}This version: December 2026\vspace{-1ex}}
\maketitle

\begin{abstract}

We study how tariffs propagate across interconnected markets when firms
compete in several destinations and their production costs depend on total
output. Market participation is represented as a bipartite network of firms
and markets, and a tariff on a single firm--market link affects quantities
across the entire network through two channels: competition within markets and
cost linkages across markets. With linear demand and quadratic costs, we
characterize equilibrium responses and introduce propagation centrality, a
link-specific measure of the total quantity adjustment generated by a marginal
tariff change. We show how network structure shapes the distribution of propagation
across links and decompose the response to a tariff into own, rival,
diversion, and indirect components. As the network becomes more connected,
gross propagation rises but the net effect on total output falls. Propagation
centrality bounds the indirect welfare effect of a tariff but determines
neither its sign nor its size, and a positive tariff can raise global welfare
even with homogeneous parameters. When all links remain active, global and
national welfare are concave quadratic functions of tariffs, which allows us
to characterize welfare-maximizing tariffs and the strategic tariff-setting
game. We give a sufficient condition for a Nash equilibrium that rules out
every unilateral deviation, including prohibitive tariffs that drive foreign
firms out of a market, and show
that, as the network grows, equilibrium tariffs may vanish or converge to a
positive level, depending on its structure. Network structure shapes both
how tariff shocks are transmitted and the incentives to set them.

\end{abstract}

{
\noindent\textbf{Keywords:} Multimarket oligopoly; firm--market networks; tariff propagation; propagation centrality;
welfare-maximizing tariffs; strategic trade policy.

\smallskip
\noindent\textbf{JEL classification:} L13; F12; F13; D85.\par}

\bigskip

\section{Introduction}

In many industries, firms operate simultaneously in multiple markets and allocate production across destinations subject to shared production, capacity, logistical, or organizational constraints. In such environments, a trade-policy intervention in one market need not remain local. A tariff imposed on a particular exporter in a particular destination changes the firm's production incentives in that market, but, as production decisions are linked across destinations, it may also affect the firm's output elsewhere. Competitors then adjust their own quantities, transmitting the initial shock further across markets. Trade-policy effects may thus depend not only on conditions in the targeted market, but also on the position of the targeted firm--market relationship within the broader structure of multimarket competition.

This paper studies how tariffs propagate through such interconnected markets and how this propagation shapes welfare and strategic-policy consequences. We represent market participation as a bipartite network connecting firms to the markets they can serve. Firms compete \`a la Cournot within each market, and each firm's production cost depends on its total output across all markets, so that output in one destination affects marginal cost and production in every other destination it serves. A tariff applied to a single firm--market relationship---which we refer to as a link---can consequently generate equilibrium adjustments throughout the network.

\begin{example}\label{ex:multimarket_propagation}

\noindent Figure~\ref{fig:example_network} illustrates a multimarket structure represented as a bipartite network. Nodes represent firms and markets, and links indicate the firm--market relationships through which firms supply different markets.

\begin{figure}[htbp]
\centering
\begin{tikzpicture}[scale=1]

\node[circle,draw,thick,minimum size=0.8cm] (f1) at (0,2) {$1$};
\node[circle,draw,thick,minimum size=0.8cm] (f2) at (2.5,2) {$2$};
\node[circle,draw,thick,minimum size=0.8cm] (f3) at (5,2) {$3$};
\node[circle,draw,thick,minimum size=0.8cm] (f4) at (7.5,2) {$4$};

\node[rectangle,draw,thick,minimum width=0.9cm,minimum height=0.7cm] (mA) at (1.25,0) {$A$};
\node[rectangle,draw,thick,minimum width=0.9cm,minimum height=0.7cm] (mB) at (3.75,0) {$B$};
\node[rectangle,draw,thick,minimum width=0.9cm,minimum height=0.7cm] (mC) at (6.25,0) {$C$};

\draw[thick] (f1) -- (mA);
\draw[very thick,dashed] (f1) -- (mB);
\draw[thick] (f2) -- (mA);
\draw[thick] (f2) -- (mB);
\draw[thick] (f3) -- (mB);
\draw[thick] (f3) -- (mC);
\draw[thick] (f4) -- (mC);

\end{tikzpicture}
\caption{A bipartite network of firms (circles) and markets (squares).}
\label{fig:example_network}
\end{figure}
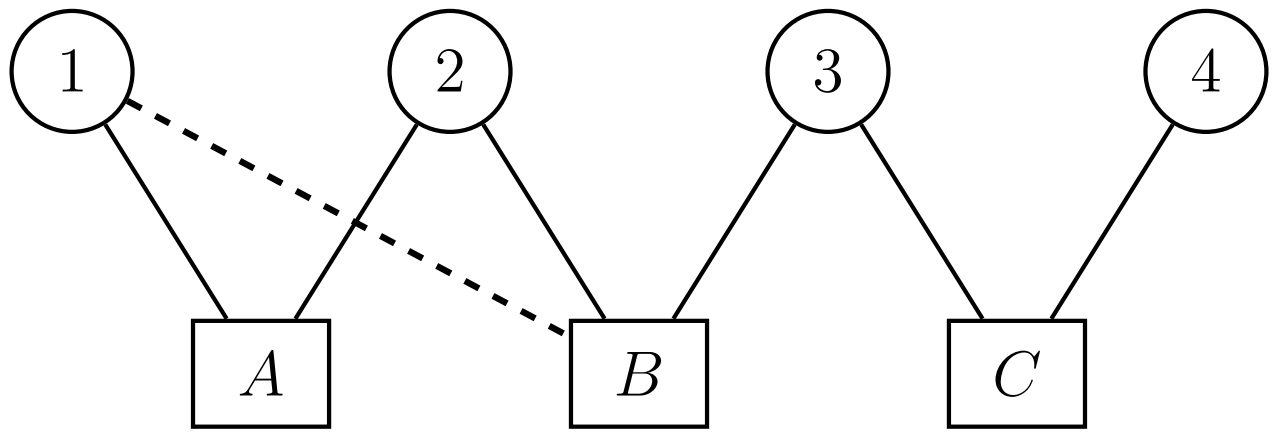

\noindent Suppose that a tariff is imposed on firm $1$ in market $B$, the dashed link in the figure. The tariff changes the cost of supplying market $B$ and affects firm $1$'s output there. Because the firm's cost depends on its total output, this adjustment also changes its production in market $A$. Firm $2$ responds in both markets $A$ and $B$, and the adjustment propagates further through firms $3$ and $4$ via their interactions in markets $B$ and $C$. As a result, a tariff on firm $1$ in market $B$ affects markets and firms that do not interact directly with the targeted link.
\end{example}

The example illustrates that the equilibrium effects of tariffs are inherently a network phenomenon. This matters most for trade-policy instruments that target individual exporters in specific markets, such as antidumping duties or firm-specific trade restrictions, when the targeted firms serve many destinations from common production or capacity. Steel, automotive manufacturing, shipping, and semiconductors are natural examples of such industries.

Standard trade models with heterogeneous firms allow exporters to serve multiple destinations, but most of them treat a firm's decisions in different markets as independent once its characteristics are given. They therefore abstract from the strategic interdependence that arises when a firm's production decisions across destinations are linked through its costs. When costs are linked in this way, a shock in one market changes the behavior of the firm, and of its competitors, in other markets. With many firms and markets, these spillovers form chains of adjustments, which alternate between competition within markets and cost linkages across markets, and can reach firms and markets far from the link where the shock originates. The mechanism is static and does not rely on repeated interaction. From an industrial organization perspective, a link-specific tariff is a per-unit cost shock to a single firm--market relationship, so our propagation results apply equally to other link-specific cost shocks, such as excise taxes, regulatory compliance costs, or transport costs.

We build on the networked Cournot model of \citet{bimpikis2019network}, in which firms compete in quantities on a bipartite firm--market network. They characterize equilibrium quantities and use this characterization to study how changes in the network itself, through entry into new markets and mergers, affect profits and consumer welfare. They do not consider trade policy. We ask instead how a tariff on a single link is transmitted through a \emph{given} network, and how this transmission shapes welfare and strategic policy. A tariff enters the model as a cost shock to one link, so the equilibrium keeps the linear structure of the original model, and the response of every quantity to any tariff can be computed exactly. Our contribution lies in what is built on this representation rather than in the equilibrium characterization itself.

Our first contribution is to characterize the propagation mechanism. We define the \emph{propagation centrality} of a link as the total size of the quantity adjustments, across all firms and markets, generated by a marginal change in the tariff on that link. It ranks firm--market links by how strongly a shock originating at each of them spreads through the network. We show that links occupying equivalent positions in the network have the same propagation centrality, so that in a circle network of any size every link propagates shocks equally. We then compare four benchmark participation structures: the complete, star, line, and circle networks. We also decompose the response to a tariff into the responses of the taxed link, of its rivals in the same market, of the taxed firm's other markets, and of all remaining links. As the network becomes more connected, the responses of links far from the taxed one increasingly offset the expansion of its rivals and of the taxed firm's other markets, so that gross propagation rises and the net effect on total output falls.

Our second contribution is to examine the welfare consequences of tariff propagation. We derive the marginal effects of a tariff on global and country-level welfare and show that propagation centrality bounds the size of the part of the welfare effect that operates through quantity adjustments. Neither the sign nor the size of the welfare effect, however, can be inferred from propagation centrality alone, because a tariff generates a signed set of quantity adjustments that affect consumer surplus, home-firm profits, and tariff revenue differently. In our comparison of benchmark networks, even the sign of the effect on global welfare depends on the topology, and the tariff that spreads most widely, in the complete network, has the smallest effect on global welfare in absolute value.

We then characterize welfare-maximizing tariffs. We call a tariff profile \emph{interior} if it yields strictly positive equilibrium quantities on all feasible links. Over interior profiles, global welfare is a concave quadratic function of tariffs, with linear first-order conditions. We establish necessary and sufficient conditions for free trade to maximize global welfare among interior profiles, both when subsidies are allowed and when tariffs are restricted to be nonnegative. These conditions may fail even when demand and cost parameters are the same in every market and for every firm: by shifting production across the network, a positive tariff can mitigate distortions arising from multimarket Cournot competition and raise global welfare.

Our third contribution is to study strategic trade policy when countries set tariffs noncooperatively. Each country simultaneously chooses tariffs on the foreign firms that can supply its domestic market, taking the tariffs of other countries as given. As long as every link remains active, each country's welfare is strictly concave and quadratic in its own tariffs, so the first-order conditions of all countries form a linear system, whose solution is the natural candidate for a Nash equilibrium. This candidate is an equilibrium only if no country gains from any unilateral deviation, including a prohibitive tariff that drives a foreign firm out of its market, and we give a sufficient condition for this that requires evaluating the candidate alone. Equilibrium tariffs differ substantially across network structures. In our five-country comparison, they are between 50\% and 80\% higher in the line and circle networks, where each foreign firm supplies only two markets, than in the complete and star networks, where it supplies all of them. When demand and cost parameters are common to all countries and firms, this condition holds in complete and star networks of any size, so the solution of the first-order conditions is a Nash equilibrium. As the number of countries grows, equilibrium tariffs vanish in inverse proportion to it in the complete network, but converge to a positive level in the star network. The way a network expands thus shapes the strength of strategic protection, not only the propagation of shocks.

The remainder of the paper is organized as follows. Section~\ref{sec:related} discusses the related literature. Sections~\ref{sec:model} and~\ref{sec:equilibrium} present the model and characterize equilibrium. Section~\ref{sec:centrality} develops the analysis of tariff propagation and introduces propagation centrality. Section~\ref{sec:topology} studies how network topology shapes propagation across benchmark participation structures and decomposes the response to a tariff. Section~\ref{sec:welfare} analyzes the welfare effects of tariffs, characterizes welfare-maximizing tariffs, and studies the tariff-setting game. Section~\ref{sec:conclusion} concludes and discusses extensions. All proofs are in the Appendix.

\section{Related Literature}
\label{sec:related}

This paper relates to the literatures on strategic trade policy, competition on
networks, multimarket oligopoly, and the propagation of shocks in networks.

On the trade side, we build on oligopolistic trade and strategic trade policy.
\citet{brander1981intra} and \citet{brander1983reciprocal} show how strategic
interaction among oligopolistic firms can generate reciprocal trade in
homogeneous goods, and \citet{dixit1984international},
\citet{brander1984trade}, and \citet{eaton1986optimal} analyze trade-policy
intervention under imperfect competition. \citet{brander1985export} show how
governments can use trade policy to shift profits toward domestic firms, and the
literature on trade-policy cooperation studies the divergence between nationally
optimal and internationally efficient policies
\citep{bagwell1999economic,ossa2014trade}. These incentives reappear in our
setting, where a government's optimal tariff also depends on the structure of
the network. Our welfare analysis is also related to
\citet{lahiri1988helping}, who show that under Cournot competition, policies
that reallocate production across firms can reduce welfare when they shift
output toward less efficient producers; in our model, the network determines
toward which firms and markets a tariff shifts production.

A close antecedent is \citet{bown2007trade}, who study how an import
restriction in one country affects an exporter's sales in other destinations.
In their segmented-market Cournot framework, increasing marginal costs link the
exporter's decisions across markets and generate trade deflection and trade
depression. These effects appear in our model as particular components of the
response to a tariff, now on an arbitrary
bipartite firm--market network. Closest to our focus on tariffs and
networks, \citet{pin2025network} studies how country-specific tariffs affect
trade flows, prices, welfare, and the structure of the global trade network. There, nodes are countries linked in a
directed acyclic graph, and tariffs can eliminate links and redirect trade
toward third countries. In our model, nodes are firms and markets, the network
is fixed, and tariffs act through quantities on existing links, so that their
effects travel through strategic competition within markets and firms'
cross-market cost linkages.

On the modeling side, \citet{ilkilic2009cournot} introduces Cournot competition
on a bipartite network of firms and markets with linear demand and quadratic
costs, proves that the equilibrium is unique, and expresses equilibrium
quantities through a network centrality measure. \citet{bimpikis2019network}
characterize equilibrium quantities through supply paths in the line graph of
the network and use this characterization to study how entry and mergers affect
profits and consumer welfare. Our framework adds link-specific tariffs to this
model, and our propagation centrality measures the response of the network to a
shock rather than the level of equilibrium quantities. Related work studies the
computation of equilibria in network Cournot competition
\citep{abolhassani2014network} and the efficiency of equilibria in large markets
when a network defines which trades are feasible \citep{nava2015efficiency}.
None of these papers considers trade policy.

The cross-market mechanism in our model goes back to
\citet{bulow1985multimarket}, who show that, when a firm's costs are linked
across markets, a shock in one market also changes the behavior of the firm
and of its competitors in the other market. A network of many firms and markets turns
this two-market spillover into chains of cost linkages and within-market
competition, along which a shock on one link reaches firms and markets far from
it. Another strand of the multimarket literature, following
\citet{bernheim1990multimarket} and \citet{evans1994living}, studies how
multimarket contact sustains collusion in repeated interaction, a channel that
is absent from our static model.

More broadly, we connect to the literature on networks and economic
interactions \citep{bloch2007formation,jackson2015games,newman2010networks}.
\citet{acemoglu2012network} show how microeconomic shocks propagate through
input--output linkages and can generate aggregate fluctuations, and
\citet{acemoglu2016networks} and \citet{carvalho2018production} emphasize the
role of network structure in amplifying or attenuating local disturbances.
\citet{ballester2006key} identify key players in linear network games, and
\citet{galeotti2020targeting} characterize optimal interventions when actions
generate network spillovers. In the same spirit, propagation centrality
identifies the firm--market links on which a tariff has the largest effect on
the rest of the network.

\section{The Model}
\label{sec:model}

We consider a Cournot environment in which firms producing a homogeneous good
compete in several markets. Each firm can serve only some markets, and firms
interact strategically wherever they meet. Let $\mathcal{F}=\{1,\dots,n\}$
denote the set of firms and $\mathcal{M}=\{1,\dots,m\}$ the set of markets. We
interpret each market as a destination country, and each firm
$i\in\mathcal F$ has a home country $h(i)\in\mathcal M$. Market access is
described by a bipartite graph
$\mathcal{G} \subseteq \mathcal{F} \times \mathcal{M}$, where $(i,k)\in\mathcal{G}$ indicates that firm $i$ can supply market $k$. A
link $(i,k)\in\mathcal G$ is domestic if $h(i)=k$ and foreign if
$h(i)\neq k$; only foreign links are subject to trade policy.

We take the network $\mathcal{G}$ as exogenous. It describes the firm--market
relationships that are feasible over the horizon considered, which may reflect
technological, regulatory, or historical factors outside the model. This
abstracts from endogenous entry and allows us to focus on how trade-policy
shocks propagate across a given set of market-access opportunities. Membership
of a link in $\mathcal G$ does not require the corresponding equilibrium
quantity to be strictly positive.

Let $g = |\mathcal{G}|$ denote the number of feasible links. We write
$\mathbb{R}^{g}$ for the space of real vectors indexed by $\mathcal{G}$ and
$\mathbb{R}^{g \times g}$ for the space of real matrices indexed by pairs of
elements of $\mathcal{G}$; vectors are column vectors. The component of
$\mathbf x \in \mathbb{R}^{g}$ corresponding to link $(i,k)$ is denoted
$x_{(i,k)}$, or simply $x_{ik}$ when no ambiguity arises, whereas firm- and
market-level variables are indexed directly by $i \in \mathcal{F}$ and
$k \in \mathcal{M}$.

Let $q_{ik}\ge 0$ denote the quantity that firm $i$ sells in market $k$. Total
output of firm $i$ and total supply in market $k$ are
\[
Q_{Fi}=\sum_{k:(i,k)\in\mathcal{G}} q_{ik}
\qquad\text{and}\qquad
Q_{Mk}=\sum_{i:(i,k)\in\mathcal{G}} q_{ik}.
\]
Inverse demand in market $k$ is
\begin{equation}
P_k(Q_{Mk}) = \alpha_k - \beta_k Q_{Mk},
\label{inv:dem}
\end{equation}
with intercept $\alpha_k>0$ and slope $\beta_k>0$, so markets may differ in
both size and price responsiveness. Firm $i$ has costs
\begin{equation}
C_i(Q_{Fi}) = c_i Q_{Fi}^2,
\label{c:i}
\end{equation}
with $c_i > 0$. The assumption that costs depend on total output across
markets is central to our framework, as it generates the cross-market linkages
that underpin propagation. It captures environments in which firms face
increasing marginal costs because of shared production capacity, common
inputs, congestion, or organizational frictions.\footnote{The quadratic form
is adopted for tractability: it implies linear marginal costs and a
closed-form interior equilibrium. The propagation mechanism itself relies only
on marginal costs that depend on total output across markets.}

Trade policy takes the form of per-unit tariffs on foreign links. A tariff
$\tau_{(i,k)}$ on a foreign link $(i,k)$ is set by country $k$ and changes the
per-unit cost of firm $i$'s sales in market $k$; on domestic links we set
$\tau_{(i,k)}=0$.\footnote{The framework accommodates negative tariffs,
which correspond to per-unit subsidies. From now on, our economic
interpretations describe the effects of raising a tariff; lowering it, or
granting a subsidy, has the opposite effects. Where negative tariffs
matter, as for welfare-maximizing tariffs and deviations in the tariff game
(Section~\ref{sec:welfare}), we say so explicitly.} We first
treat tariffs as exogenous shocks. This captures environments in which firms
take trade policy as given in the short run, and separates the analysis of
propagation from the political economy of policy formation.
Section~\ref{sec:welfare} then endogenizes tariffs.

Let $\mathbf{q} \in \mathbb{R}_{+}^{g}$ collect the quantities on all feasible
links and $\bm{\tau} \in \mathbb{R}^{g}$ the corresponding tariffs, with zero
entries on domestic links. Taking tariffs as given, firm $i$ chooses
$\{q_{ik}\}_{k:(i,k)\in\mathcal{G}}$ to maximize
\begin{equation}
\pi_i(\mathbf q,\bm{\tau}) =
\sum_{k:(i,k)\in\mathcal{G}} \left[ P_k(Q_{Mk}) - \tau_{(i,k)} \right] q_{ik}
- C_i(Q_{Fi}).
\label{prof:i}
\end{equation}

\section{Equilibrium}
\label{sec:equilibrium}

Firms simultaneously choose quantities, taking competitors' quantities as
given. As each firm's profit is strictly concave in its own quantities, the
complementarity conditions
\begin{equation}
q_{ik}\geq 0,
\qquad
\frac{\partial \pi_i(\mathbf q,\bm{\tau})}{\partial q_{ik}}\leq 0,
\qquad
q_{ik}
\frac{\partial \pi_i(\mathbf q,\bm{\tau})}{\partial q_{ik}}=0,
\qquad (i,k)\in\mathcal G,
\label{eq:kkt_link}
\end{equation}
are necessary and sufficient for equilibrium. We call a link \emph{active} if
it carries a strictly positive equilibrium quantity and \emph{inactive}
otherwise, and we call an equilibrium \emph{interior} if all feasible links are
active. On an active link, the marginal profit condition holds with equality,
which under \eqref{inv:dem} and \eqref{c:i} reads
\begin{equation}
\alpha_k - \beta_k Q_{Mk} - \beta_k q_{ik}
- \tau_{(i,k)} - 2c_i Q_{Fi} = 0.
\label{foc:i}
\end{equation}

\subsection{Interaction matrix}

In an interior equilibrium, conditions \eqref{foc:i} hold on all feasible links
and form the linear system
\begin{equation}
D\mathbf q=\boldsymbol\alpha-\bm{\tau},
\label{eq:system}
\end{equation}
where $\boldsymbol\alpha \in \mathbb{R}^{g}$ collects the demand intercepts,
$\alpha_{(i,k)}=\alpha_k$, and $D \in \mathbb{R}^{g \times g}$ is the
\emph{interaction matrix} of \citet{bimpikis2019network}, with entries
\begin{equation}
D_{(i,k),(j,\ell)}=
\begin{cases}
2(\beta_k+c_i) & \text{if } i=j,\ k=\ell,\\
2c_i & \text{if } i=j,\ k\neq\ell,\\
\beta_k & \text{if } i\neq j,\ k=\ell,\\
0 & \text{otherwise.}
\end{cases}
\label{eq:interaction}
\end{equation}
The matrix $D$ captures both demand-side and cost-side interactions. Diagonal
entries reflect the marginal effect of a firm's own output in a given market,
and off-diagonal entries capture two distinct sources of interaction. Two links
that share a market ($k=\ell$) interact through $\beta_k$, which reflects
standard Cournot competition through market demand, whereas two links that
share a firm ($i=j$) interact through $2c_i$, which reflects the dependence of
the firm's marginal cost on its total output.

\begin{lemma}
\label{lem:decomposition}
The interaction matrix $D$ is symmetric positive definite.
\end{lemma}

When some links are inactive, the system \eqref{eq:system} need not hold, and
the equilibrium conditions \eqref{eq:kkt_link} take the form of the linear
complementarity problem
\begin{equation}
\mathbf q\geq \mathbf{0},
\qquad
D\mathbf q-(\boldsymbol\alpha-\bm{\tau})\geq \mathbf{0},
\qquad
\mathbf q^\top
\left[D\mathbf q-(\boldsymbol\alpha-\bm{\tau})\right]=0.
\label{eq:lcp}
\end{equation}
As $D$ is symmetric, these are the optimality conditions of the quadratic
program
\begin{equation}
\max_{\mathbf q\geq0}
\Bigl\{
(\boldsymbol\alpha-\bm{\tau})^\top\mathbf q
-
\frac{1}{2}\mathbf q^\top D\mathbf q
\Bigr\},
\label{eq:quadratic_program}
\end{equation}
and, as $D$ is positive definite, its objective is strictly concave, so the
conditions characterize a \emph{unique} maximizer. This gives a global
characterization of equilibrium that allows some feasible links to carry zero
output. We denote by
\[
\mathcal A(\bm{\tau})=\{(i,k)\in\mathcal G:q_{ik}^*>0\}
\]
the set of active links in the equilibrium under tariff vector $\bm{\tau}$.

\begin{proposition}
\label{prop:equilibrium}
For every tariff vector $\bm{\tau}\in \mathbb{R}^{g}$, the Cournot game has a
unique equilibrium. If $\mathcal A(\bm{\tau})$ is nonempty, equilibrium
quantities on active links are
\begin{equation}
\mathbf q_{\mathcal A}^*
=
D_{\mathcal A}^{-1}
\left(
\boldsymbol\alpha_{\mathcal A}-\bm{\tau}_{\mathcal A}
\right),
\label{eq:active_equilibrium}
\end{equation}
where $D_{\mathcal A}$ is the principal submatrix of $D$ indexed by
$\mathcal A(\bm{\tau})$, and equilibrium quantities on all other links are zero. In
particular, an interior equilibrium is
\begin{equation}
\mathbf q^* = D^{-1}(\boldsymbol\alpha-\bm{\tau}).
\label{eq:equilibrium}
\end{equation}
\end{proposition}

As there are finitely many possible sets of active links, and equilibrium
quantities are affine in tariffs whenever the set of active links remains
unchanged, the equilibrium quantity vector is a piecewise affine function of
tariffs. Because $D$ is positive definite, this function is also continuous,
although it is generally not differentiable where the set of active links
changes.

\subsection{Network interpretation}

Following \citet{bimpikis2019network}, strategic interactions are represented
by the \emph{line graph} of the bipartite participation network: each node is
a link $(i,k)$, and two links are adjacent whenever they share a firm or a
market. The weights of this interaction network are the off-diagonal entries
of the interaction matrix in \eqref{eq:interaction}, collected in the weighted
adjacency matrix
\begin{equation}
E=D-\operatorname{diag}(D),
\label{eq:weighted_adjacency}
\end{equation}
where $\operatorname{diag}(D)$ is the diagonal matrix with the diagonal entries
of $D$, so that $E_{(i,k),(j,\ell)}$ equals $\beta_k$ if the two links share
market $k$, $2c_i$ if they share firm $i$, and zero otherwise.
Hence, a shock to an active link affects the neighboring active links that
share its firm or its market, and these in turn transmit the shock to further links,
generating chains of propagation across the network.

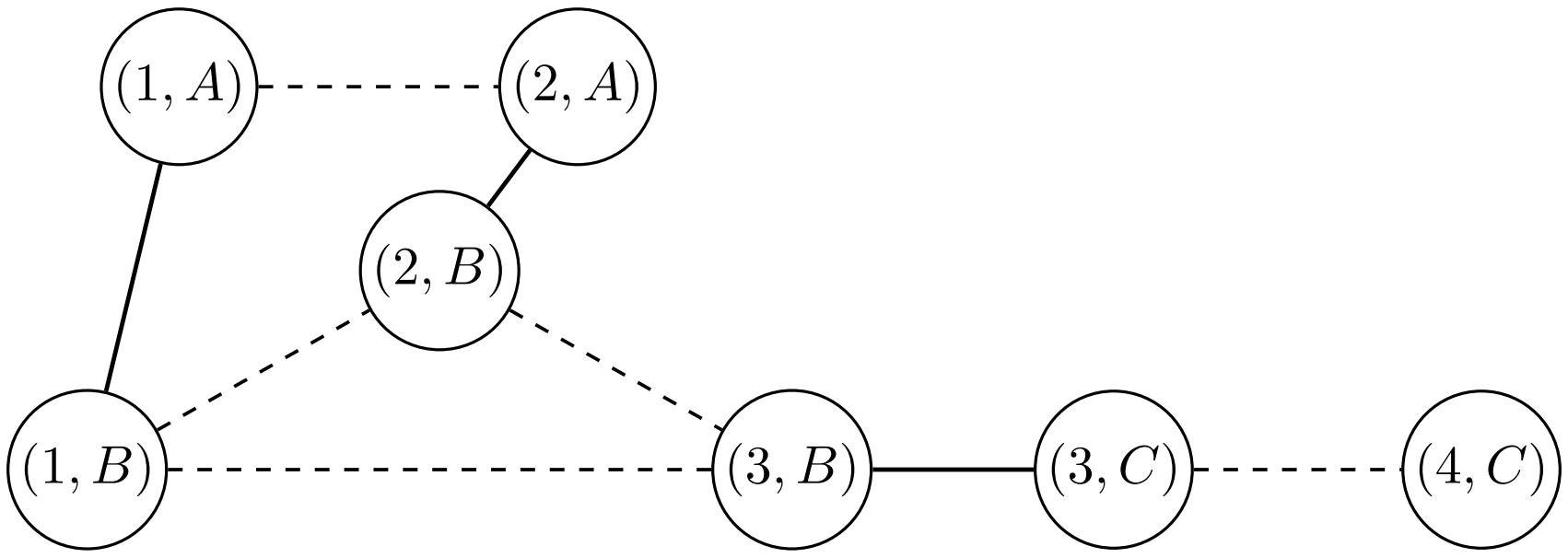
\begin{figure}[htbp]
\centering
\begin{tikzpicture}[scale=1.1]

\tikzset{
node style/.style={
circle,
draw,
line width=0.6pt,
minimum size=0.32cm,
inner sep=1pt,
font=\small
}
}

\node[node style] (a1) at (1.4,4.2) {$(1,A)$};
\node[node style] (a2) at (4.0,4.2) {$(2,A)$};

\node[node style] (b1) at (0.8,1.7) {$(1,B)$};
\node[node style] (b2) at (3.1,3.0) {$(2,B)$};
\node[node style] (b3) at (5.4,1.7) {$(3,B)$};

\node[node style] (c1) at (7.5,1.7) {$(3,C)$};
\node[node style] (c2) at (9.9,1.7) {$(4,C)$};

\draw[line width=0.9pt] (a1)--(b1);
\draw[line width=0.9pt] (a2)--(b2);
\draw[line width=0.9pt] (b3)--(c1);

\draw[dashed,line width=0.7pt] (a1)--(a2);
\draw[dashed,line width=0.7pt] (b1)--(b2);
\draw[dashed,line width=0.7pt] (b2)--(b3);
\draw[dashed,line width=0.7pt] (b1)--(b3);
\draw[dashed,line width=0.7pt] (c1)--(c2);

\end{tikzpicture}

\caption{Line graph induced by the bipartite network shown in
Figure~\ref{fig:example_network}.}
\label{fig:interactiongraph}
\end{figure}

Figure~\ref{fig:interactiongraph} illustrates the interaction network induced
by the bipartite network shown in Figure~\ref{fig:example_network}. Solid
edges connect links that share a firm, and dashed edges connect links that
share a market.

\section{Centrality and Tariff Propagation}
\label{sec:centrality}

This section uses the inverse of the interaction matrix to study how marginal
tariff changes propagate across firm--market links and to measure the resulting
quantity adjustments.

\subsection{Propagation of tariff changes}

Consider a marginal change in the tariff on an active link
$(i,k)\in\mathcal A(\bm{\tau})$, and let
$\mathbf e^{\mathcal A}_{(i,k)}\in\mathbb R^{|\mathcal A|}$ denote the unit vector
with a $1$ in the position of link $(i,k)$. As long as the tariff change does
not alter $\mathcal A(\bm{\tau})$, differentiating
\eqref{eq:active_equilibrium} yields
\begin{equation}
\frac{\partial\mathbf q_{\mathcal A}^*}
{\partial\tau_{(i,k)}}
=
-D_{\mathcal A}^{-1}\mathbf e^{\mathcal A}_{(i,k)}.
\label{eq:active_tariff_propagation}
\end{equation}
In an interior equilibrium, $\mathcal A(\bm{\tau})=\mathcal G$, and
\eqref{eq:active_tariff_propagation} reduces to
\begin{equation}
\frac{\partial\mathbf q^*}{\partial\tau_{(i,k)}}
=
-D^{-1}\mathbf e_{(i,k)},
\qquad\text{that is,}\qquad
\frac{\partial q_{j\ell}^*}{\partial\tau_{(i,k)}}
=
-(D^{-1})_{(j,\ell),(i,k)}
\quad\text{for every }(j,\ell)\in\mathcal G.
\label{eq:visual_propagation}
\end{equation}
The negative of the $(i,k)$-th column of $D^{-1}$ therefore describes how a
marginal tariff change on link $(i,k)$ affects equilibrium quantities
throughout the network. In the rest of the paper, we work with interior
equilibria and therefore with $D^{-1}$. Around an equilibrium in which some
links are inactive, the same analysis applies on the active links with
$D_{\mathcal A}^{-1}$ in place of $D^{-1}$, as long as the set of active links
does not change. Where tariffs that deactivate links matter, as in the analysis
of Nash equilibria in Section~\ref{sec:welfare}, we say so explicitly.

\subsection{Propagation centrality}

To summarize the potential of a link to transmit shocks throughout the network,
we define the \emph{propagation centrality} of link $(i,k)$ in network
$\mathcal G$ as
\begin{equation}
\mathcal C_{(i,k)}(\mathcal G) =
\sum_{(j,\ell)\in\mathcal G}
\left|
(D^{-1})_{(j,\ell),(i,k)}
\right|.
\label{eq:propagation_centrality}
\end{equation}
In an interior equilibrium, by \eqref{eq:visual_propagation}, propagation
centrality is the sum of the absolute quantity responses to a marginal tariff
change on link $(i,k)$, over all links of the network, the taxed link
included.\footnote{Although tariffs apply only to foreign links, propagation
centrality is defined for all feasible links as a structural measure of their
potential to transmit link-specific shocks.}

Propagation centrality is related to walk-based centrality measures. Under
homogeneous parameters, $\beta_k=\beta$ and $c_i=c$, the interaction matrix
can be written as $D=2(\beta+c)(I+\gamma E)$ with $\gamma=1/[2(\beta+c)]$, so
that, whenever $\rho(\gamma E)<1$, where $\rho(\cdot)$ denotes the spectral
radius, $D^{-1}=\gamma\sum_{r\ge0}(-\gamma E)^r$, as in Theorem~1 of
\citet{bimpikis2019network}. The $((j,\ell),(i,k))$ entry of $E^r$ is the total
weight of the walks of length $r$ between the two links, so marginal quantity
responses are then sums of weighted walks, as in Katz--Bonacich centrality,
except that walks of odd length enter with a negative sign. Propagation
centrality takes absolute values only after these signed contributions have
been summed, so walks of odd and even length may offset each other within an
entry of $D^{-1}$. The spectral-radius condition is restrictive. The results
below do not require it, because they rely on $D^{-1}$ directly and not on its
walk expansion.

\section{Network Topology and Propagation}
\label{sec:topology}
\label{sec:illustration}

We now examine how network topology shapes the distribution of propagation
centrality across firm--market links. From now on, there are $n$ firms and $n$
markets, and each market is a country. Countries and firms are in one-to-one
correspondence: firm $i$ is the home firm of country $i$, $h(i)=i$, and its
domestic market is market $i$; all other firms supplying market $i$ are
foreign. We use this correspondence here and in Section~\ref{sec:welfare},
but the equilibrium and propagation results of the previous sections
do not require it.

\subsection{Benchmark topologies and the distribution of propagation}

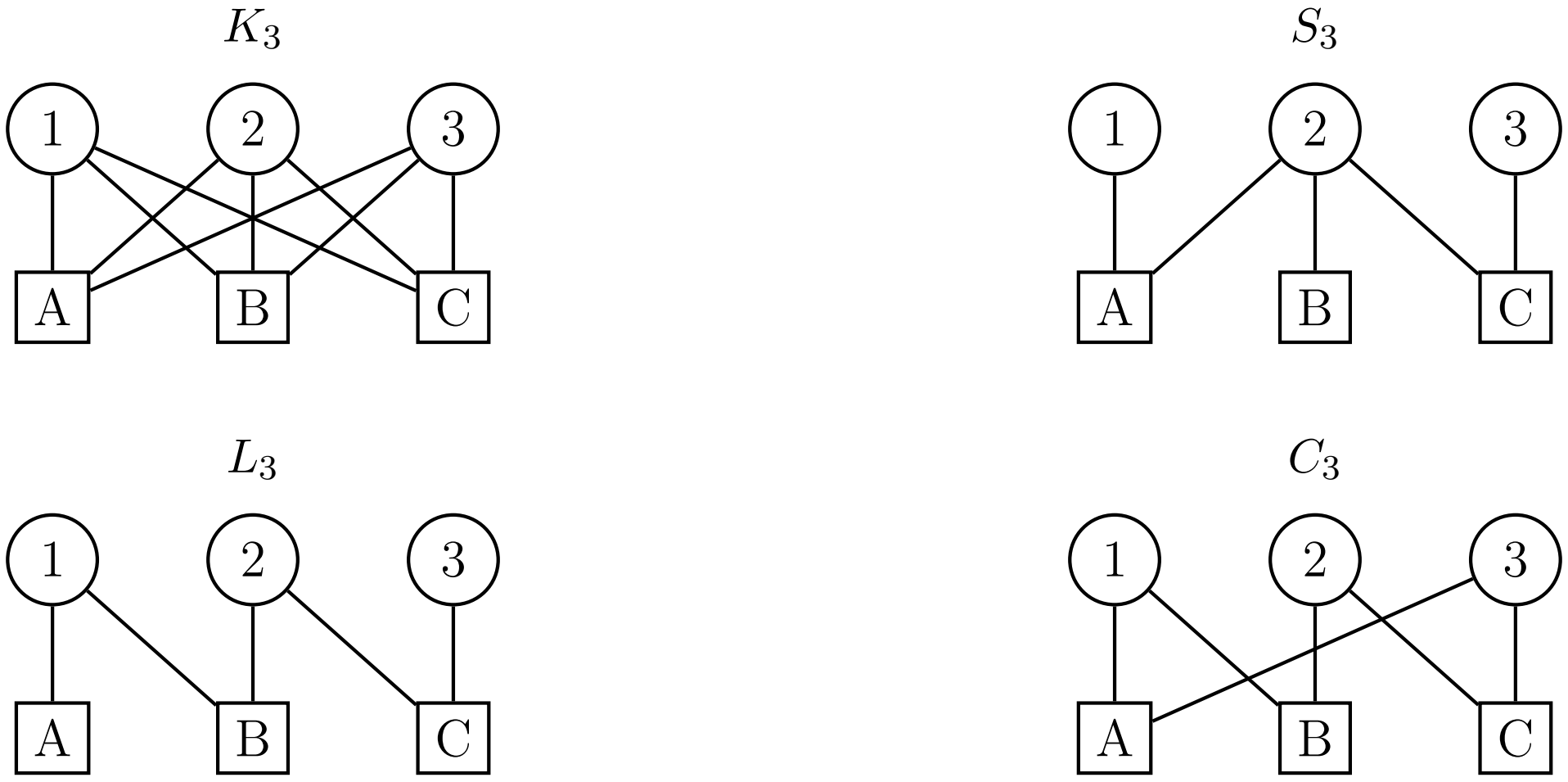
\begin{figure}[htbp]
\centering

\begin{minipage}{0.48\textwidth}
\centering
\begin{tikzpicture}[scale=0.9]

\node[font=\small\bfseries] at (1.8,2.5) {$K_3$};

\node[circle,draw,thick] (f1) at (0,1.6) {1};
\node[circle,draw,thick] (f2) at (1.8,1.6) {2};
\node[circle,draw,thick] (f3) at (3.6,1.6) {3};

\node[rectangle,draw,thick] (A) at (0,0) {A};
\node[rectangle,draw,thick] (B) at (1.8,0) {B};
\node[rectangle,draw,thick] (C) at (3.6,0) {C};

\foreach \i in {1,2,3}{
  \foreach \j in {A,B,C}{
    \draw[line width=0.8pt] (f\i)--(\j);
  }
}

\end{tikzpicture}
\end{minipage}
\hfill
\begin{minipage}{0.48\textwidth}
\centering
\begin{tikzpicture}[scale=0.9]

\node[font=\small\bfseries] at (1.8,2.5) {$S_3$};

\node[circle,draw,thick] (f1) at (0,1.6) {1};
\node[circle,draw,thick] (f2) at (1.8,1.6) {2};
\node[circle,draw,thick] (f3) at (3.6,1.6) {3};

\node[rectangle,draw,thick] (A) at (0,0) {A};
\node[rectangle,draw,thick] (B) at (1.8,0) {B};
\node[rectangle,draw,thick] (C) at (3.6,0) {C};

\draw[line width=0.8pt] (f2)--(A);
\draw[line width=0.8pt] (f2)--(B);
\draw[line width=0.8pt] (f2)--(C);
\draw[line width=0.8pt] (f1)--(A);
\draw[line width=0.8pt] (f3)--(C);

\end{tikzpicture}
\end{minipage}

\vspace{6mm}

\begin{minipage}{0.48\textwidth}
\centering
\begin{tikzpicture}[scale=0.9]

\node[font=\small\bfseries] at (1.8,2.5) {$L_3$};

\node[circle,draw,thick] (f1) at (0,1.6) {1};
\node[circle,draw,thick] (f2) at (1.8,1.6) {2};
\node[circle,draw,thick] (f3) at (3.6,1.6) {3};

\node[rectangle,draw,thick] (A) at (0,0) {A};
\node[rectangle,draw,thick] (B) at (1.8,0) {B};
\node[rectangle,draw,thick] (C) at (3.6,0) {C};

\draw[line width=0.8pt] (f1)--(A);
\draw[line width=0.8pt] (f1)--(B);
\draw[line width=0.8pt] (f2)--(B);
\draw[line width=0.8pt] (f2)--(C);
\draw[line width=0.8pt] (f3)--(C);

\end{tikzpicture}
\end{minipage}
\hfill
\begin{minipage}{0.48\textwidth}
\centering
\begin{tikzpicture}[scale=0.9]

\node[font=\small\bfseries] at (1.8,2.5) {$C_3$};

\node[circle,draw,thick] (f1) at (0,1.6) {1};
\node[circle,draw,thick] (f2) at (1.8,1.6) {2};
\node[circle,draw,thick] (f3) at (3.6,1.6) {3};

\node[rectangle,draw,thick] (A) at (0,0) {A};
\node[rectangle,draw,thick] (B) at (1.8,0) {B};
\node[rectangle,draw,thick] (C) at (3.6,0) {C};

\draw[line width=0.8pt] (f1)--(A);
\draw[line width=0.8pt] (f1)--(B);
\draw[line width=0.8pt] (f2)--(B);
\draw[line width=0.8pt] (f2)--(C);
\draw[line width=0.8pt] (f3)--(C);
\draw[line width=0.8pt] (f3)--(A);

\end{tikzpicture}
\end{minipage}

\caption{Benchmark participation structures for $n=3$.}
\label{fig:topologies}

\end{figure}

We consider four benchmark bipartite participation structures, which range
from complete participation to sparse and structured networks. In the
\emph{complete network} $K_n$, every firm supplies every market. In the
(firm-centered) \emph{star network} $S_n$, a hub firm supplies all markets and
each remaining firm supplies only its home market; in the examples below the
hub is the middle firm (firm~2 for $n=3$ and firm~3 for $n=5$), which is without
loss of generality, as relabeling firms and markets only permutes the rows and
columns of $D$. In the \emph{line network} $L_n$, firm $i$ supplies markets $i$
and $i+1$ for $i=1,\dots,n-1$, and firm $n$ supplies only market $n$. The
\emph{circle network} $C_n$ closes the chain, with firm $n$ supplying markets
$n$ and $1$. Figure~\ref{fig:topologies} illustrates these structures for
$n=3$.

We summarize the distribution of propagation centrality within a network by
its maximum $\mathcal C_{\max}(\mathcal G)=\max_{(i,k)\in\mathcal G}\mathcal
C_{(i,k)}(\mathcal G)$, its average $\mathcal C_{\text{avg}}(\mathcal
G)=\frac1g\sum_{(i,k)\in\mathcal G}\mathcal C_{(i,k)}(\mathcal G)$, and its
dispersion $\mathcal C_{\text{disp}}(\mathcal G)$, the standard deviation of
$\mathcal C_{(i,k)}(\mathcal G)$ across the $g$ links. The first is the largest
gross quantity response that a marginal tariff shock can generate, the second
the average magnitude of gross propagation, and the third how unevenly
propagation is distributed.

The next proposition relates dispersion to the positions that links occupy in
the interaction network. An \emph{automorphism} of the interaction network is a
permutation of links that preserves the weighted interaction structure, that
is, a permutation matrix $P$ such that $PDP^\top=D$. Two links are
\emph{structurally equivalent} if some automorphism maps one into the other,
which requires that both the network topology and the parameters that
determine interaction strengths are preserved.

\begin{proposition}
\label{prop:C_disp}
Structurally equivalent links have the same propagation centrality. If any two
links are structurally equivalent, propagation centrality is the same on all
links and $\mathcal C_{\text{disp}}(\mathcal G)=0$.
\end{proposition}

Shocks to structurally equivalent links generate quantity-response vectors
that coincide up to a permutation of links, and hence have the same
propagation centrality. Links in positions that are not equivalent, by
contrast, generally differ in propagation centrality. Table~\ref{tab:baseline} reports the three statistics for the
benchmark topologies with $n=3$ and $\beta=c=1$. In $K_3$ and $C_3$ all links are
structurally equivalent, so Proposition~\ref{prop:C_disp} implies zero
dispersion. The star and the line display positive dispersion: in $S_3$ the hub
firm's links to the peripheral markets have the highest centrality ($0.848$)
and the peripheral firms' links the lowest ($0.462$), and in $L_3$ the highest
value is at the interior link $(2,B)$ ($0.833$) and the lowest at the end link
$(3,C)$ ($0.444$).

\begin{table}[htbp]
\centering
\caption{Summary statistics of propagation centrality across benchmark
topologies ($n=3$)}
\label{tab:baseline}

\begin{tabular}{lcccc}
\toprule
Topology
& $\mathcal C_{\max}(\mathcal G)$
& $\mathcal C_{\text{avg}}(\mathcal G)$
& $\mathcal C_{\text{disp}}(\mathcal G)$
& $\mathcal C_{\text{avg}}(\mathcal G)/g$ \\
\midrule
$K_3$ & 1.6143 & 1.6143 & 0.0000 & 0.1794 \\
$S_3$ & 0.8476 & 0.6671 & 0.1743 & 0.1334 \\
$L_3$ & 0.8333 & 0.6944 & 0.1405 & 0.1389 \\
$C_3$ & 1.0000 & 1.0000 & 0.0000 & 0.1667 \\
\bottomrule
\end{tabular}

\end{table}

Comparisons across networks require more care. The topologies differ in the
number of feasible links ($g=9$ in $K_3$, $g=5$ in $S_3$ and $L_3$, $g=6$ in
$C_3$), and propagation centrality sums absolute responses across all of them,
so the larger values of $\mathcal C_{\text{avg}}(\mathcal G)$ in more connected
networks partly reflect the number of responses aggregated. The last column of
Table~\ref{tab:baseline} reports $\mathcal C_{\text{avg}}(\mathcal G)/g$, the
average absolute equilibrium quantity response across all ordered pairs of
targeted and responding links. It substantially narrows the differences, from
$0.1334$ in $S_3$ to $0.1794$ in $K_3$, but does not eliminate them, so
differences in interaction structure remain relevant.

\subsection{Propagation and network size}

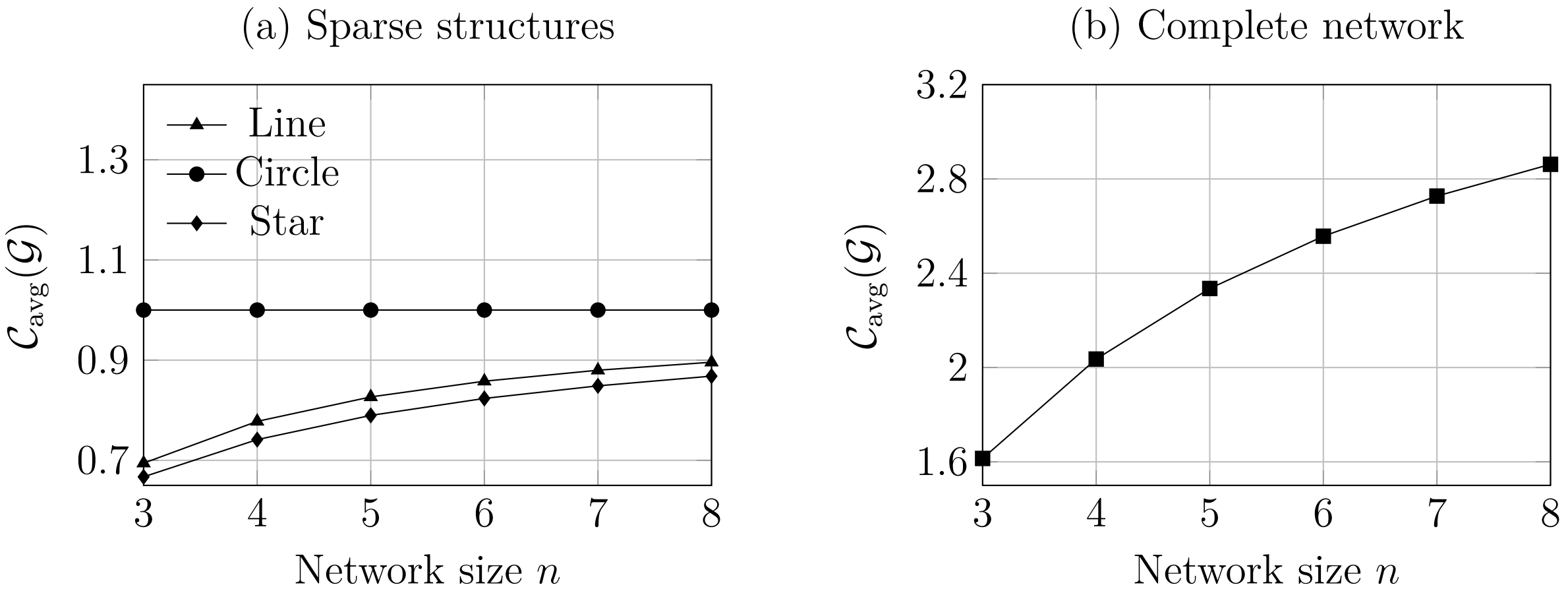
\begin{figure}[!htbp]
\centering

\begin{minipage}[t]{0.49\textwidth}
\centering
\begin{tikzpicture}
\begin{axis}[
width=0.9\linewidth,
height=5.6cm,
xlabel={Network size $n$},
ylabel={$\mathcal C_{\text{avg}}(\mathcal{G})$},
xmin=3, xmax=8,
ymin=0.65, ymax=1.45,
xtick={3,4,5,6,7,8},
ytick={0.70,0.90,1.10,1.30},
grid=major,
title={(a) Sparse structures},
legend style={at={(0.02,0.98)},anchor=north west,draw=none,fill=none}
]
\addplot[mark=triangle*] coordinates {(3,0.6944)(4,0.7778)(5,0.8266)(6,0.8580)(7,0.8799)(8,0.8959)};
\addlegendentry{Line}
\addplot[mark=*] coordinates {(3,1.0000)(4,1.0000)(5,1.0000)(6,1.0000)(7,1.0000)(8,1.0000)};
\addlegendentry{Circle}
\addplot[mark=diamond*] coordinates {(3,0.6671)(4,0.7414)(5,0.7897)(6,0.8236)(7,0.8487)(8,0.8681)};
\addlegendentry{Star}
\end{axis}
\end{tikzpicture}
\end{minipage}
\hfill
\begin{minipage}[t]{0.49\textwidth}
\centering
\begin{tikzpicture}
\begin{axis}[
width=0.9\linewidth,
height=5.6cm,
xlabel={Network size $n$},
ylabel={$\mathcal C_{\text{avg}}(\mathcal{G})$},
xmin=3, xmax=8,
ymin=1.5, ymax=3.2,
xtick={3,4,5,6,7,8},
ytick={1.6,2.0,2.4,2.8,3.2},
grid=major,
title={(b) Complete network}
]
\addplot[mark=square*] coordinates {(3,1.6143)(4,2.0359)(5,2.3352)(6,2.5570)(7,2.7273)(8,2.8620)};
\end{axis}
\end{tikzpicture}
\end{minipage}

\caption{Average propagation centrality as network size increases. Panel (a)
compares sparse participation structures (line, circle, and star); panel (b)
reports the complete network separately.}
\label{fig:centralitygrowth}
\end{figure}

Figure~\ref{fig:centralitygrowth} shows how average propagation centrality
varies with network size under the same calibration. The figure starts at
$n=3$ because, for $n=2$, the circle and complete networks coincide, as do the
line and star networks. Average propagation centrality does not grow in the
circle network, grows gradually in the line and star networks, and grows
substantially more in the complete network. As the numbers of firms, markets,
and feasible links change together, these patterns are descriptive properties
of the benchmark families and not pure size effects, but they show that how a
network is expanded, and not only how many firms and markets it contains,
shapes how much gross propagation grows. For the circle network, the next
proposition shows that average propagation centrality is the same for every
$n$.

\begin{proposition}
\label{prop:circle}
Suppose that $\beta_k=\beta$ for all $k\in\Mset$ and $c_i=c$ for all
$i\in\Fset$. In the circle network $C_n$, $n\ge 2$, every link has propagation
centrality $1/\beta$, so $\mathcal C_{\max}(C_n)=\mathcal C_{\text{avg}}(C_n)=1/\beta$
and $\mathcal C_{\text{disp}}(C_n)=0$.
\end{proposition}

Propagation centrality in the circle network thus depends only on the demand
slope, and not on network size or on the cost parameter.\footnote{The
proof uses only that the links can be labeled $+$ and $-$ so that every
interaction joins links with opposite labels, and that every row of $E$ sums
to $\beta+2c$. In the line network $L_n$, the two end links have a single
neighbor, so the same argument gives
$\mathcal C_{(i,k)}(L_n)<1/\beta$ for every link, consistent with
Table~\ref{tab:baseline}.}

\subsection{Composition of the response to a tariff}
\label{sec:composition}

Propagation centrality aggregates responses of different sign and economic
origin. For a tariff on link $(i,k)$, the interior responses
$\partial q_{j\ell}^*/\partial\tau_{(i,k)}=-(D^{-1})_{(j,\ell),(i,k)}$ can be
grouped according to how link $(j,\ell)$ relates to the taxed link:
\begin{align*}
\rho^{\mathrm{own}}_{(i,k)}&=\frac{\partial q^*_{ik}}{\partial\tau_{(i,k)}},
&
\rho^{\mathrm{riv}}_{(i,k)}&=\sum_{j\neq i}
\frac{\partial q^*_{jk}}{\partial\tau_{(i,k)}},\\
\rho^{\mathrm{div}}_{(i,k)}&=\sum_{\ell\neq k}
\frac{\partial q^*_{i\ell}}{\partial\tau_{(i,k)}},
&
\rho^{\mathrm{ind}}_{(i,k)}&=\sum_{j\neq i,\,\ell\neq k}
\frac{\partial q^*_{j\ell}}{\partial\tau_{(i,k)}},
\end{align*}
where the sums run over feasible links. These are, respectively, the response of
the taxed link itself, of its rivals in the taxed market, of the same firm's
sales in its other markets (diversion), and of all links sharing neither the
firm nor the market with the taxed link. The latter arise only through
higher-order interactions. The \emph{net output response} is
$\nu_{(i,k)}=\rho^{\mathrm{own}}_{(i,k)}+\rho^{\mathrm{riv}}_{(i,k)}
+\rho^{\mathrm{div}}_{(i,k)}+\rho^{\mathrm{ind}}_{(i,k)}$, the change in total
output across all links. We also report $\theta_{(i,k)}=1-\nu_{(i,k)}/\rho^{\mathrm{own}}_{(i,k)}$,
the share of the direct reduction in the taxed link's output that is offset by
responses elsewhere.

In the three-country Cournot model of \citet{bown2007trade}, a tariff by one
country on an exporter raises that exporter's sales to third markets (trade
deflection), raises other exporters' sales to the taxed market (import-source
diversion), and lowers third countries' exports to the exporter's home market
(trade depression). The responses $\rho^{\mathrm{div}}$ and
$\rho^{\mathrm{riv}}$ are the network analogues of the first two effects, and
$\rho^{\mathrm{ind}}$ generalizes the third. In their setting, trade
depression operates on a single link. In a network, $\rho^{\mathrm{ind}}$
collects the responses of all links that share neither the firm nor the market
with the taxed link, including links several steps away from it, which the
tariff reaches only through chains of cost linkages and within-market
competition. Its size therefore depends on the network, and, as we show below,
it becomes more important as the network grows.

\begin{proposition}
\label{prop:net_response}
In an interior equilibrium, the net output response to a tariff on link
$(i,k)$ is
\begin{equation}
\nu_{(i,k)}=-\bigl(D^{-1}\mathbf 1\bigr)_{(i,k)}.
\label{eq:net_response}
\end{equation}
If all rows of $D$ have a common sum $r$, then $\nu_{(i,k)}=-1/r$ for every
link. In particular, under homogeneous parameters,
$\nu=-1/[(n+1)\beta+2nc]$ in the complete network $K_n$ and
$\nu=-1/(3\beta+4c)$ in the circle network $C_n$.
\end{proposition}

Table~\ref{tab:composition} reports the decomposition for the benchmark
networks with $n=3$ and $\beta=c=1$. In all cases, the taxed link's own output
falls, its rivals and the firm's other markets, where they exist, expand, the
links that share neither the firm nor the market with the taxed link reduce
their total output, and total output falls ($\nu<0$), so $\theta\in(0,1)$.

\begin{table}[htbp]
\centering
\caption{Composition of the response to a tariff on link $(i,k)$ ($n=3$,
$\beta=c=1$)}
\label{tab:composition}
\begin{tabular}{llcccccc}
\toprule
Topology & Link & $\rho^{\mathrm{own}}$ & $\rho^{\mathrm{riv}}$ &
$\rho^{\mathrm{div}}$ & $\rho^{\mathrm{ind}}$ & $\nu$ & $\theta$ \\
\midrule
$K_3$ & all links & $-0.543$ & $+0.343$ & $+0.414$ & $-0.314$ & $-0.100$ & $0.816$ \\
\midrule
$S_3$ & $(1,A),(3,C)$ & $-0.276$ & $+0.105$ & $0$ & $-0.062$ & $-0.233$ & $0.155$ \\
      & $(2,B)$ & $-0.383$ & $0$ & $+0.267$ & $-0.067$ & $-0.183$ & $0.522$ \\
      & $(2,A),(2,C)$ & $-0.419$ & $+0.105$ & $+0.286$ & $-0.038$ & $-0.067$ & $0.841$ \\
\midrule
$L_3$ & $(1,A)$ & $-0.344$ & $0$ & $+0.188$ & $-0.038$ & $-0.194$ & $0.435$ \\
      & $(1,B)$ & $-0.376$ & $+0.128$ & $+0.188$ & $-0.051$ & $-0.111$ & $0.705$ \\
      & $(2,B)$ & $-0.385$ & $+0.128$ & $+0.205$ & $-0.115$ & $-0.167$ & $0.567$ \\
      & $(2,C)$ & $-0.376$ & $+0.094$ & $+0.205$ & $-0.034$ & $-0.111$ & $0.705$ \\
      & $(3,C)$ & $-0.274$ & $+0.094$ & $0$ & $-0.043$ & $-0.222$ & $0.187$ \\
\midrule
$C_3$ & all links & $-0.396$ & $+0.143$ & $+0.220$ & $-0.110$ & $-0.143$ & $0.639$ \\
\bottomrule
\end{tabular}
\end{table}

Two patterns stand out. First, how much of the direct output
reduction is offset elsewhere depends on the taxed link's
position: $\theta$ is smallest for links with a single neighbor,
those of the peripheral firms in $S_3$ and the end links of
$L_3$, and largest for the links of $K_3$ ($0.816$) and for the
hub's links to the peripheral markets in $S_3$ ($0.841$). Second, a more
connected network transmits a tariff more widely but less
strongly in net terms. In the complete network, gross responses
grow with $n$, as $\mathcal C_{\text{avg}}(\mathcal G)$ rises
(Figure~\ref{fig:centralitygrowth}), yet the net output response
shrinks in absolute value (Proposition~\ref{prop:net_response}):
with $\beta=c=1$, $\nu=-0.100$, $-0.0625$, and $-0.040$ for
$n=3$, $5$, and $8$. More links adjust, and by more in total, but
their increases and decreases increasingly cancel out, so total
output falls by less. The indirect response plays a growing role
in this cancellation: $\rho^{\mathrm{ind}}$ goes from $-0.314$ for
$n=3$ to $-0.515$ for $n=5$ and $-0.666$ for $n=8$, offsetting a
growing part of the expansion of the taxed link's rivals and of
the firm's other markets.

\section{Welfare Analysis}
\label{sec:welfare}

We now turn to the welfare consequences of tariff-induced quantity
adjustments, with countries and firms in one-to-one correspondence as in
Section~\ref{sec:topology}. Consumer surplus in country $k$ is
\begin{equation}
CS_k(Q_{Mk})
=
\int_0^{Q_{Mk}} P_k(x)\,dx
-
P_k(Q_{Mk})Q_{Mk}
=
\frac{1}{2}\beta_k Q_{Mk}^2,
\label{eq:consumer_surplus}
\end{equation}
and global welfare is the sum of consumer surplus, firm profits, and tariff
revenue across all countries:
\begin{equation}
W(\mathbf q,\bm\tau)
=
\sum_{k=1}^n CS_k(Q_{Mk})
+
\sum_{i=1}^n \pi_i(\mathbf q,\bm\tau)
+
\sum_{(i,k)\in\mathcal G}
\tau_{(i,k)}q_{ik}.
\label{eq:global_welfare}
\end{equation}
Tariff payments are transfers between firms and governments, so they cancel
from global welfare, and, by \eqref{inv:dem}, \eqref{c:i}, and \eqref{prof:i},
\begin{equation}
W(\mathbf q)
=
\sum_{k=1}^n
\int_0^{Q_{Mk}}P_k(x)\,dx
-
\sum_{i=1}^n C_i(Q_{Fi}).
\label{eq:global_welfare_reduced}
\end{equation}
Tariffs therefore affect global welfare only through equilibrium quantities.
Country welfare is different, because each country internalizes its home
firm's profits and the tariff revenue collected in its domestic market:
\begin{equation}
W_k(\mathbf q,\bm\tau)
=
CS_k(Q_{Mk})
+
\pi_k(\mathbf q,\bm\tau)
+
\sum_{i:(i,k)\in\mathcal G}
\tau_{(i,k)}q_{ik}.
\label{eq:country_welfare}
\end{equation}

\subsection{Marginal welfare effects and propagation}

Let $W^*(\bm\tau)=W(\mathbf q^*(\bm\tau))$ and
$W_r^*(\bm\tau)=W_r(\mathbf q^*(\bm\tau),\bm\tau)$ denote global welfare and
the welfare of country $r$ evaluated at the equilibrium induced by $\bm\tau$,
and let $\mathbf g=\nabla_{\mathbf q}W(\mathbf q)$ and
$\mathbf g^r=\nabla_{\mathbf q}W_r(\mathbf q,\bm\tau)$ denote their gradients
with respect to link-level quantities. In an interior equilibrium, quantity
responses are given by \eqref{eq:visual_propagation}. As global welfare
\eqref{eq:global_welfare_reduced} does not depend directly on tariffs, the
marginal effect of a tariff on equilibrium global welfare is
\begin{equation}
\frac{dW^*}{d\tau_{(i,k)}}
=
-\mathbf g^\top D^{-1}\mathbf e_{(i,k)}.
\label{eq:marginal_global_welfare}
\end{equation}
Country welfare \eqref{eq:country_welfare} may also depend directly on the
tariff, so the marginal effect on the equilibrium welfare of country $r$ is
\begin{equation}
\frac{dW_r^*}{d\tau_{(i,k)}}
=
\frac{\partial W_r}{\partial\tau_{(i,k)}}
-
(\mathbf g^r)^\top D^{-1}\mathbf e_{(i,k)}.
\label{eq:marginal_country_welfare}
\end{equation}
The first term is the direct effect of the tariff, and the second operates
through equilibrium quantity adjustments. For a tariff imposed by country $k$
on a foreign firm $i$, the direct effect is
\[
\frac{\partial W_r}{\partial\tau_{(i,k)}}
=
\begin{cases}
q_{ik}, & \text{if } r=k,\\
-q_{ik}, & \text{if } r=h(i),\\
0, & \text{otherwise}.
\end{cases}
\]
The tariff thus generates a revenue gain for the imposing country and an
equal profit loss for the exporting country, which cancel in the aggregate;
all other countries are affected only through quantity adjustments. The next
result bounds these adjustments by propagation centrality, with
$\|\mathbf x\|_\infty=\max_{(j,\ell)\in\mathcal G}|x_{j\ell}|$ for
$\mathbf x\in\mathbb R^g$.

\begin{proposition}
\label{prop:welfare_bound}
In an interior equilibrium, for every foreign link $(i,k)$ and every
country~$r$, the indirect marginal effect on welfare of a tariff on $(i,k)$
satisfies
\begin{equation}
\left|(\mathbf g^r)^\top
\frac{\partial\mathbf q^*}{\partial\tau_{(i,k)}}\right|
\leq
\|\mathbf g^r\|_\infty\,\mathcal C_{(i,k)}(\mathcal G),
\label{eq:welfare_bound}
\end{equation}
and the same bound holds for global welfare, with $\mathbf g$ in place of
$\mathbf g^r$.
\end{proposition}

Proposition~\ref{prop:welfare_bound} establishes a precise but limited
connection between propagation centrality and welfare. For a given welfare
gradient, a higher propagation centrality raises the upper bound on the
indirect welfare effect, but it does not imply a larger effect, because
quantity responses may differ in sign and welfare weight across links. For
the imposing country and the exporting country, the bound leaves out the direct
effects in \eqref{eq:marginal_country_welfare}, the revenue gain and the
profit loss, respectively.

For the imposing country, the marginal effect at free trade has a simple
decomposition. If the free-trade equilibrium is interior and country $k$ taxes
a foreign firm $i$ supplying its market, differentiating
\eqref{eq:country_welfare} at $\bm\tau=\mathbf 0$ gives
\begin{equation}
\left.\frac{dW_k^*}{d\tau_{(i,k)}}\right|_{\bm\tau=\mathbf 0}
=
\left.\frac{dCS_k^*}{d\tau_{(i,k)}}\right|_{\bm\tau=\mathbf 0}
+
\left.\frac{d\pi_k^*}{d\tau_{(i,k)}}\right|_{\bm\tau=\mathbf 0}
+
q_{ik}^*(\mathbf 0),
\label{eq:welfare_imposing}
\end{equation}
as the derivative of tariff revenue at free trade reduces to the pre-tariff
imports of the taxed firm. The first two terms collect all the equilibrium
quantity adjustments generated by the tariff and therefore depend on the
propagation structure of the network. A marginal tariff thus reduces the
imposing country's welfare exactly when the induced loss in consumer surplus
exceeds the revenue gain plus the induced change in home-firm profits. The
decomposition is local: a finite tariff may deactivate links, and equilibrium
must then be computed on the new active set.

\subsection{Welfare across topologies}

We now show how network structure shapes the local welfare effects of tariffs
across the benchmark topologies of Section~\ref{sec:topology}.

\begin{example}\label{ex:welfare_topologies}

\noindent Consider the topologies $K_5$, $S_5$, $L_5$, and $C_5$, with country $A$
hosting firm $1$, country $B$ hosting firm $2$, and so on, and the calibration
$\alpha=10$ and $\beta=c=1$.
Starting from free trade, country $B$ introduces a marginal tariff on a
single foreign firm supplying its market, holding all other tariffs at zero.
For each topology, Table~\ref{tab:welfare_country_b_links} reports
$dW_r^*/d\tau_{(i,B)}$ at $\bm\tau=\mathbf 0$ for each country $r$, together
with the marginal effect on global welfare.

\begin{table}[htbp]
\centering
\caption{Marginal country-level welfare effects at free trade of a tariff
on a foreign link in market $B$ ($n=5$)}
\label{tab:welfare_country_b_links}

\begin{tabular}{lrrrr}
\toprule
 & $K_5$ & $S_5$ & $L_5$ & $C_5$ \\
\cmidrule(lr){2-2}
\cmidrule(lr){3-3}
\cmidrule(lr){4-4}
\cmidrule(lr){5-5}
Country & $(1,B)$ & $(3,B)$ & $(1,B)$ & $(1,B)$ \\
\midrule
A     & $-0.5741$ & $-0.0270$ & $-0.9463$ & $-1.1158$ \\
B     & $+0.2119$ & $+0.5631$ & $+1.0363$ & $+1.2171$ \\
C     & $+0.1077$ & $-0.3119$ & $-0.0339$ & $-0.0470$ \\
D     & $+0.1077$ & $-0.0270$ & $-0.0055$ & $-0.0470$ \\
E     & $+0.1077$ & $-0.0270$ & $-0.0008$ & $-0.2114$ \\
\midrule
Aggregate & $-0.0391$ & $+0.1701$ & $+0.0499$ & $-0.2041$ \\
\bottomrule
\end{tabular}

\medskip
\begin{minipage}{0.9\textwidth}
\footnotesize
\textit{Note:} Each tariff is considered in isolation.
By symmetry, the results for the remaining foreign links in
market $B$ under $K_5$ are obtained by permuting the
corresponding exporting countries.
\end{minipage}
\end{table}

\noindent In the complete network, symmetry implies that the identity of the taxed
foreign firm only permutes the effects across non-imposing countries. In the
star, line, and circle networks, market $B$ has a single foreign supplier, yet
the distribution and aggregate size of the welfare effects differ
substantially across topologies, and even the sign of the effect on global
welfare differs. If country $B$ instead taxes all its foreign suppliers at a
common marginal rate, the effects in the sparse networks are unchanged, and in
$K_5$ they are the sums of the four link-specific effects, so the imposing
country gains in all four networks, but global welfare falls in the complete
and circle networks and rises in the star and line networks.
\end{example}

Propagation centrality alone thus does not determine welfare effects. The taxed
link in $K_5$ has the highest propagation centrality in the example ($2.34$,
against $1.05$ in $S_5$, $0.81$ in $L_5$, and $1$ in $C_5$), yet its effect on
global welfare is the smallest in absolute value, about one fifth of that in
$C_5$. Nor do the differences reflect a monotone relationship between
connectivity and welfare: each entry combines signed quantity responses with
country-specific marginal welfare values, as in
\eqref{eq:marginal_country_welfare}, plus, for the imposing country, the
direct revenue effect in \eqref{eq:welfare_imposing}.

\subsection{Welfare-maximizing and Nash equilibrium tariffs}

Having studied how exogenous tariff changes affect equilibrium
quantities and welfare, we now endogenize trade policy. We first
characterize the tariffs that maximize global welfare and then
study a non-cooperative game in which each country chooses the
tariffs on the foreign firms that serve its domestic market.

Only tariffs on foreign links are policy instruments, as domestic
links carry no tariff. Let
\[
\mathcal G^F
=
\{(i,k)\in\mathcal G:h(i)\neq k\},
\qquad
g_F:=|\mathcal G^F|,
\]
denote the set and number of foreign links, let
$\bm{\tau}^F\in\mathbb R^{g_F}$ collect the tariffs on these links,
and let $H\in\mathbb R^{g\times g_F}$ be the selection matrix whose
column for the foreign link $(i,k)$ is the unit vector
$\mathbf e_{(i,k)}\in\mathbb R^g$. Thus $H\bm{\tau}^F$ is the full
tariff vector, with zero entries on domestic links, and we write
$\qvec^*(\bm\tau^F)$ for $\qvec^*(H\bm\tau^F)$. Following
Section~\ref{sec:equilibrium}, we call a tariff vector
$\bm\tau^F$ \emph{interior} if the equilibrium it induces is
interior, that is, if $q^*_{ik}(\bm\tau^F)>0$ for every
$(i,k)\in\mathcal G$, and we denote by
$\mathcal T^I\subseteq\mathbb R^{g_F}$ the set of interior tariff
vectors. By Proposition~\ref{prop:equilibrium},
$\qvec^*(\bm\tau^F)=D^{-1}(\avec-H\bm\tau^F)$ on $\mathcal T^I$, so
$\mathcal T^I$ is open and convex and equilibrium quantities are
affine in tariffs on it. Outside $\mathcal T^I$, some links are
inactive and equilibrium is given by \eqref{eq:active_equilibrium}.

\subsubsection*{Global welfare}

Let $W^*(\bm\tau^F)=W(\qvec^*(\bm\tau^F))$ denote equilibrium global
welfare. Substituting the affine equilibrium quantities into
\eqref{eq:global_welfare_reduced} makes it a quadratic function of the
tariffs on foreign links.

\begin{lemma}
\label{lem:global_quadratic}

Equilibrium global welfare is a concave quadratic function of the
tariffs on foreign links over $\mathcal T^I$:
\begin{equation}
W^*(\bm{\tau}^F)
=
a+\mathbf b^\top\bm{\tau}^F
-
\frac12
(\bm{\tau}^F)^\top\Xi\bm{\tau}^F,
\label{eq:global_quadratic_representation}
\end{equation}
where $a\in\mathbb R$, $\mathbf b\in\mathbb R^{g_F}$, and
$\Xi\in\mathbb R^{g_F\times g_F}$ is symmetric positive semidefinite.

\end{lemma}

As global welfare is concave over the open and convex set
$\mathcal T^I$, interior welfare-maximizing tariffs are
characterized by first-order conditions.

\begin{proposition}
\label{prop:efficient_tariff}

An interior tariff vector $\bm{\tau}^{F*}$ maximizes global welfare
over $\mathcal T^I$ if and only if $\Xi\bm{\tau}^{F*}=\mathbf b$. In
particular, if free trade is interior, it maximizes global welfare
over $\mathcal T^I$ if and only if $\mathbf b=\mathbf 0$.

\end{proposition}

The maximization is over all interior tariff vectors, so some components of
$\bm\tau^{F*}$ may be negative, that is, subsidies;
Proposition~\ref{prop:free_trade} below restricts attention to nonnegative
tariffs. The matrix $\Xi$ captures the curvature of global welfare with
respect to foreign-link tariffs and need not be positive definite.
As shown in the proof of Lemma~\ref{lem:global_quadratic},
$\operatorname{rank}(\Xi)\leq 2n-1$, so $\Xi$ is singular whenever
$g_F>2n-1$, and an interior welfare-maximizing tariff vector, if
it exists, is then not unique. The reason is economic: global
welfare depends on aggregate consumption in each market and
aggregate production by each firm, rather than on the allocation
of quantities across individual firm--market links, so distinct
tariff vectors may induce the same aggregates and hence the same
level of global welfare. By contrast, each country's equilibrium
welfare is strictly concave in its own tariffs over interior
profiles (Lemma~\ref{lem:country_quadratic} below).

When free trade is interior,
\eqref{eq:global_quadratic_representation} gives
$\mathbf b=\nabla_{\bm{\tau}^F}W^*(\mathbf 0)$, so $b_{(i,k)}$ is the
marginal effect on global welfare of a tariff on the foreign link
$(i,k)$ at free trade. By \eqref{eq:marginal_global_welfare}, it
weighs the induced quantity response on every link by the
price--cost margin on that link,
\begin{equation}
b_{(i,k)}
=
\sum_{(j,\ell)\in\mathcal G}\beta_\ell\, q^*_{j\ell}(\mathbf 0)\,
\frac{\partial q^*_{j\ell}}{\partial\tau_{(i,k)}}\Big|_{\bm\tau=\mathbf 0},
\label{eq:b_closed_form}
\end{equation}
because, by \eqref{foc:i}, price exceeds marginal cost by
$\beta_\ell q^*_{j\ell}(\mathbf 0)$ on link $(j,\ell)$ at free trade
(the proof of Proposition~\ref{prop:free_trade} derives
\eqref{eq:b_closed_form} in matrix form). The next result
characterizes free trade as the optimum when tariffs must be
nonnegative.

\begin{proposition}
\label{prop:free_trade}

Suppose that free trade is interior. Then free trade maximizes
global welfare over the nonnegative interior tariff vectors,
$\mathcal T^I\cap\{\bm\tau^F\ge\mathbf 0\}$, if and only if
$\mathbf b\le\mathbf 0$, that is, if and only if no tariff on a
foreign link raises global welfare at the margin.

\end{proposition}

Equation~\eqref{eq:b_closed_form} explains why neither
$\mathbf b=\mathbf 0$ nor $\mathbf b\le\mathbf 0$ need hold. At free trade, Cournot firms restrict output, so the
margin $\beta_\ell q^*_{j\ell}(\mathbf 0)$ on each active link is
the welfare gain from one more unit on that link. A tariff lowers
output on the taxed link but raises it on others, and it increases
global welfare whenever it shifts output toward links with larger
margins, so that the gains outweigh the losses. These results are
local: they concern interior tariff vectors and do not rule out
welfare gains from tariffs that deactivate links. The next example
shows that both conditions may fail even under homogeneous demand
and cost parameters.

\begin{example}\label{ex:welfare_increase}

\noindent Consider two countries, $A$ and $B$, with home firms $1$ and $2$. Firm~1
supplies both markets, and firm~2 supplies only market $B$, so $(1,B)$ is the
only foreign link. Demand and cost parameters are homogeneous, with
$\alpha=10$ and $\beta=c=1$, and $t=\tau_{(1,B)}$ denotes country $B$'s tariff
on firm~1. As long as the three links remain active, equilibrium quantities
are
\[
q_{1A}(t)=\frac{45}{22}+\frac{2}{11}\,t,
\qquad
q_{1B}(t)=\frac{10}{11}-\frac{4}{11}\,t,
\qquad
q_{2B}(t)=\frac{25}{11}+\frac{1}{11}\,t .
\]
The tariff thus reduces firm~1's output in market $B$, increases its output
in market $A$, and induces firm~2 to expand in market $B$. Substituting the equilibrium quantities into global
welfare gives
\[
W(t)
=
\frac{30225}{968}
+
\frac{30}{121}t
-
\frac{23}{242}t^2.
\]
Hence $b_{(1,B)}=W'(0)=30/121>0$, so free trade does not maximize global
welfare even locally. As $W''(t)=-23/121<0$, the unique interior
welfare-maximizing tariff is $t^*=30/23$. All links remain active at $t^*$,
because $q_{1B}(t)$, the only quantity that decreases with the tariff, reaches
zero at $t=5/2>t^*$.
\end{example}

\subsubsection*{Nash equilibrium}

We now consider a non-cooperative trade-policy game in which
countries simultaneously choose the tariffs on the foreign firms
that can supply their domestic markets. For each country $k$, let
\[
\mathcal G_k^F
=
\{(i,\ell)\in\mathcal G^F:\ell=k\},
\qquad
n_k:=|\mathcal G_k^F|,
\]
denote the set and number of foreign links in market $k$, and let
$\bm{\tau}_k\in\mathbb R^{n_k}$ collect the tariffs on these links,
which country $k$ chooses. As each foreign link belongs to exactly
one destination market, ordering foreign links by destination
market gives $\bm\tau^F=(\bm\tau_1,\dots,\bm\tau_n)$ and
$g_F=\sum_{k=1}^n n_k$. Accordingly, let $H_k\in\mathbb R^{g\times n_k}$
be the submatrix of $H$ formed by the columns of the links in
$\mathcal G_k^F$, so that $H_k\bm\tau_k$ is the vector in $\mathbb R^g$ with
country $k$'s tariffs on $\mathcal G_k^F$ and zeros elsewhere, and
$H\bm\tau^F=\sum_{k=1}^n H_k\bm\tau_k$. We write
$\bm{\tau}_{-k}:=(\bm{\tau}_\ell)_{\ell\neq k}$ for the tariffs
chosen by the other countries and
$W_k^*(\bm\tau_k;\bm\tau_{-k})=W_k(\qvec^*(\bm\tau^F),H\bm\tau^F)$
for country $k$'s equilibrium welfare, where, as above, $H$ is the selection
matrix that maps the tariffs on foreign links into the full tariff vector.

Let $\Gamma$ be the game in which each country $k$ with $n_k>0$
chooses $\bm\tau_k\in\mathbb R^{n_k}$, so that negative values,
that is, subsidies, are allowed, and obtains the payoff
$W_k^*(\bm\tau_k;\bm\tau_{-k})$. As the Cournot equilibrium is
unique for every tariff vector (Proposition~\ref{prop:equilibrium}),
payoffs are well defined for every tariff profile, including those
that deactivate links. A profile $\bm\tau^F$ is a \emph{Nash
equilibrium} of $\Gamma$ if no country has a profitable unilateral
deviation in $\mathbb R^{n_k}$, and a \emph{local Nash equilibrium}
if, for every $k$, $\bm\tau_k$ maximizes $W_k^*(\cdot;\bm\tau_{-k})$
over some neighborhood of $\bm\tau_k$. Every Nash equilibrium is a
local Nash equilibrium, and a (local) Nash equilibrium is
\emph{interior} if it is an interior tariff vector. Given
$\bm\tau_{-k}$, let $\mathcal T_k^I(\bm\tau_{-k})$ denote the set of
country $k$'s tariff vectors $\bm\tau_k$ for which the profile
$(\bm\tau_k,\bm\tau_{-k})$ is interior. Like $\mathcal T^I$, this set
is open and convex, and equilibrium quantities are affine in
$\bm\tau_k$ on it.

\begin{lemma}
\label{lem:country_quadratic}
Let $k$ be a country with $n_k>0$ and fix $\bm\tau_{-k}$. Over
$\mathcal T_k^I(\bm{\tau}_{-k})$, country $k$'s equilibrium welfare
is a strictly concave quadratic function of its own tariffs:
\begin{equation}
W_k^*(\bm{\tau}_k;\bm{\tau}_{-k})
=
a_k(\bm{\tau}_{-k})
+
\mathbf b_k(\bm{\tau}_{-k})^\top\bm{\tau}_k
-
\frac12
\bm{\tau}_k^\top
\Lambda_k
\bm{\tau}_k,
\label{eq:country_quadratic_representation}
\end{equation}
where $a_k(\bm{\tau}_{-k})\in\mathbb R$,
$\mathbf b_k(\bm{\tau}_{-k})\in\mathbb R^{n_k}$, and
$\Lambda_k\in\mathbb R^{n_k\times n_k}$ is symmetric positive definite
and does not depend on $\bm\tau_{-k}$.
\end{lemma}

By Lemma~\ref{lem:country_quadratic}, country $k$ has a unique best
response within $\mathcal T_k^I(\bm\tau_{-k})$ whenever one exists,
and it solves the first-order condition
$\Lambda_k\bm\tau_k=\mathbf b_k(\bm\tau_{-k})$. Because equilibrium
quantities are affine in the full tariff profile,
$\mathbf b_k(\bm\tau_{-k})$ is affine in the other countries'
tariffs, so stacking the first-order conditions of all countries
yields a linear system in $\bm\tau^F$.

\begin{proposition}
\label{prop:nash_characterization}
There exist a matrix $L\in\mathbb R^{g_F\times g_F}$ and a vector
$\mathbf d\in\mathbb R^{g_F}$, which depend only on the demand and
cost parameters and on the network, such that an interior tariff
profile $\bm\tau^F$ is a local Nash equilibrium of $\Gamma$ if and
only if $L\bm\tau^F=\mathbf d$. In particular, every interior Nash
equilibrium of $\Gamma$ solves $L\bm\tau^F=\mathbf d$, and, if $L$
is nonsingular, $\Gamma$ has at most one interior local Nash
equilibrium, which exists if and only if $L^{-1}\mathbf d$ is
interior.
\end{proposition}

The diagonal blocks of $L$ are the matrices $\Lambda_k$ of
Lemma~\ref{lem:country_quadratic}, and its off-diagonal blocks
measure how one country's tariffs shift the marginal incentives
$\mathbf b_k$ of another through their effects on equilibrium
quantities and home-firm profits (see the proof). Tariff choices
are thus jointly determined through the same network interactions
that govern the propagation of tariff shocks.

The system $L\bm\tau^F=\mathbf d$ identifies the only candidates
for interior Nash equilibria, and a candidate is a Nash equilibrium
of $\Gamma$ if and only if no country gains from a unilateral
deviation outside $\mathcal T_k^I(\bm\tau_{-k})$, that is, one
that deactivates some link. Neither existence nor uniqueness is
guaranteed in general; in particular, unique best responses within
$\mathcal T_k^I(\bm\tau_{-k})$ do not imply a unique Nash
equilibrium. Checking a candidate against every deviation directly
is cumbersome, because a deviation may change the set of active
links, and payoffs are then a different quadratic function on each
active set. The next result gives a sufficient condition that is
evaluated at the candidate alone. Let $\widehat{\bm\tau}^F$ be an
interior solution of $L\bm\tau^F=\mathbf d$, with full tariff
vector $\widehat{\bm\tau}=H\widehat{\bm\tau}^F$, where $H$ is again the
selection matrix, and quantities
$\widehat\qvec=\qvec^*(\widehat{\bm\tau}^F)$. For each country $k$
with $n_k>0$, let
$\mathbf g^k=\nabla_{\qvec}W_k(\widehat\qvec,\widehat{\bm\tau})$ be
the gradient of country $k$'s welfare with respect to quantities,
holding tariffs fixed, as in Section~\ref{sec:welfare}, and define
\[
\mathbf w_k
=
\widehat\qvec
-
D^{-1}\mathbf g^k\in\mathbb R^g .
\]
The entries of $\mathbf w_k$ on $\mathcal G_k^F$ are the marginal
effects of country $k$'s own tariffs on its welfare, and they
vanish because $\widehat{\bm\tau}^F$ solves the first-order
conditions (see the proof of
Proposition~\ref{prop:nash_certificate}). The condition therefore
concerns the remaining links,
$\mathcal U_k=\mathcal G\setminus\mathcal G_k^F$, whose tariffs
country $k$ does not control.

\begin{proposition}
\label{prop:nash_certificate}
Let $\widehat{\bm\tau}^F$ be an interior solution of
$L\bm\tau^F=\mathbf d$ such that $\mathbf w_k\ge\mathbf 0$ for every
country $k$ with $n_k>0$. Then:
\begin{enumerate}[label=(\roman*)]
\item $\widehat{\bm\tau}^F$ is a Nash equilibrium of $\Gamma$;
\item each $\widehat{\bm\tau}_k$ is country $k$'s unique best
response to $\widehat{\bm\tau}_{-k}$ in $\mathbb R^{n_k}$;
\item if $\widehat{\bm\tau}^F\ge\mathbf 0$, then
$\widehat{\bm\tau}^F$ is also a Nash equilibrium of the game in
which tariffs are restricted to be nonnegative.
\end{enumerate}
\end{proposition}

The result applies to any network and parameter values. The
condition is sufficient but not necessary, and it does not imply
uniqueness. The proof, in the Appendix, embeds every
quantity vector that country $k$ can induce by a unilateral
deviation in a convex set on which its welfare is a strictly
concave quadratic, and shows that the entries of $\mathbf w_k$ on
$\mathcal U_k$ are the Lagrange multipliers certifying that
$\widehat\qvec$ maximizes it. Each of these entries also has a
direct interpretation: by \eqref{eq:marginal_country_welfare} and
the symmetry of $D$, $w_{k,e}$ equals $\widehat q_e$ plus the
indirect effect on country $k$'s welfare, through equilibrium
quantities, of a marginal per-unit tax on link $e$.\footnote{On a
domestic link, which carries no tariff, this tax is hypothetical and
serves only to compute the effect.} The condition thus requires
that this indirect effect be no smaller than $-\widehat q_e$ on
every link that country $k$ does not tax.

\begin{example}
\label{ex:nash_five_country}
\noindent Consider the five-country environment of
Example~\ref{ex:welfare_topologies}, with $\alpha=10$ and
$\beta=c=1$, where each country sets tariffs on all foreign firms
that can supply its domestic market. In $K_5$, $S_5$, and $C_5$,
the solution of $L\bm\tau^F=\mathbf d$ assigns the same tariff to
all foreign links, $0.919$, $0.972$, and $1.639$, respectively (the
row $n=5$ of Table~\ref{tab:nash_size}); in $L_5$ the tariffs
are $1.565$, $1.627$, $1.637$, and $1.475$ on $(1,B)$, $(2,C)$,
$(3,D)$, and $(4,E)$. All equilibrium quantities are strictly
positive, the smallest being $0.266$, in $S_5$, so each solution is
interior. We compute the vectors $\mathbf w_k$ of
Proposition~\ref{prop:nash_certificate} exactly, with rational
numbers, for every country that sets tariffs, so that no rounding
error can affect their signs. Their entries on the
links that country $k$ does not tax are strictly positive, the
smallest being $0.447$ in $K_5$, $0.322$ in $S_5$, $0.340$ in
$L_5$, and $0.399$ in $C_5$. By
Proposition~\ref{prop:nash_certificate}, these solutions are
therefore Nash equilibria of $\Gamma$ and, a fortiori, of the game
with nonnegative tariffs.

\noindent Topology alone thus generates substantial differences in
equilibrium tariffs. Tariffs are lowest in $K_5$ and $S_5$, where
the taxed foreign firms supply all five markets, and between about
50\% and 80\% higher in $L_5$ and $C_5$, where each foreign firm
supplies only two.
\end{example}

\begin{table}[!htbp]
\centering
\caption{Equilibrium tariffs by network size ($\alpha=10$, $\beta=c=1$)}
\label{tab:nash_size}
\begin{tabular}{rcccccc}
\toprule
 & & & & \multicolumn{3}{c}{$L_n$} \\
\cmidrule(lr){5-7}
$n$ & $K_n$ & $S_n$ & $C_n$ & first link & largest & last link \\
\midrule
3  & 1.268 & 1.179 & 1.627 & 1.564 & 1.564 & 1.463 \\
4  & 1.066 & 1.053 & 1.637 & 1.565 & 1.627 & 1.474 \\
5  & 0.919 & 0.972 & 1.639 & 1.565 & 1.637 & 1.475 \\
6  & 0.808 & 0.916 & 1.639 & 1.565 & 1.638 & 1.475 \\
8  & 0.650 & 0.845 & 1.639 & 1.565 & 1.639 & 1.475 \\
10 & 0.544 & 0.801 & 1.639 & 1.565 & 1.639 & 1.475 \\
\bottomrule
\end{tabular}

\smallskip
\begin{minipage}{0.9\textwidth}
\footnotesize
\emph{Notes:} Tariff on each foreign link; in $K_n$, $S_n$, and $C_n$ all
foreign-link tariffs are equal. Columns $C_n$ and $L_n$ are computed
numerically. For $L_n$, the table shows the tariff on the first foreign
link, $(1,B)$, the largest tariff along the chain, and the tariff on the last
foreign link, from firm $n-1$ to market $n$.
\end{minipage}
\end{table}

\subsubsection*{Equilibrium tariffs and network size}

The comparison above is made at $n=5$. We now ask how equilibrium
tariffs change as the network grows within each topology, with
homogeneous parameters. In the complete and star networks, symmetry
suggests looking for \emph{uniform} profiles, in which every foreign
link carries the same tariff.

\begin{proposition}
\label{prop:nash_size}
Let $\alpha_k=\alpha$, $\beta_k=\beta$, and $c_i=c$ for all $i,k$.
In the complete network $K_n$, $n\ge2$, and the star network $S_n$,
$n\ge3$, exactly one uniform profile solves
$L\bm\tau^F=\mathbf d$; denote its tariff by $\tau^K_n$ and
$\tau^S_n$, respectively. Then:
\begin{enumerate}
\item[(i)] each of these profiles is an interior Nash equilibrium of
$\Gamma$, and also of the game in which tariffs are restricted to be
nonnegative;
\item[(ii)] $\lim_{n\to\infty} n\,\tau^{K}_n=2\alpha\beta/(\beta+2c)$;
\item[(iii)] $\lim_{n\to\infty}\tau^{S}_n=\alpha\beta^2/\bigl(4(\beta+c)^2\bigr)$.
\end{enumerate}
\end{proposition}

The proof gives $\tau^K_n$ and $\tau^S_n$ in closed form and uses
the symmetry of the two networks to compute the vectors
$\mathbf w_k$ of Proposition~\ref{prop:nash_certificate} in closed
form; the margin by which the condition holds shrinks as $1/n$ but
remains strictly positive for every $n$. Part~(ii) shows that in the
complete network the tariff on each foreign firm vanishes at rate
$1/n$: as more foreign firms compete in every market, each accounts
for a smaller share of it, and a tariff on any one of them raises
less revenue and shifts less profit toward the home firm. This does not
happen in the star network, where every market other than the hub's
has a single foreign supplier, the hub, however large the network,
so that growth adds links but no competitors, and tariffs converge
to a strictly positive limit by part~(iii).
Table~\ref{tab:nash_size} illustrates these results for $\alpha=10$
and $\beta=c=1$, together with the solutions of
$L\bm\tau^F=\mathbf d$ in the circle and line networks, computed
numerically. Tariffs fall more slowly in the star network than in
the complete network, toward the limit $0.625$. In the circle
network, where each market also has a single foreign supplier, the
uniform tariff settles at about $1.639$ from $n=5$ on. In the line
network, tariffs away from the ends converge to this same value, and
the tariffs on the first and last links settle at $1.565$ and $1.475$,
so the line differs from the circle only near its ends.

In the circle and line networks no closed form is available, but
the condition of Proposition~\ref{prop:nash_certificate} can be
checked network by network. As the proof of
Proposition~\ref{prop:nash_size} shows, the signs involved depend
only on $n$ and $c/\beta$. For $c=\beta$, which includes the
calibration of Table~\ref{tab:nash_size}, we have checked the
condition for every $n\le50$, computing exactly with rational
numbers as in Example~\ref{ex:nash_five_country}. The
solutions of $L\bm\tau^F=\mathbf d$ are therefore interior Nash
equilibria of $\Gamma$ in $C_n$ and $L_n$ for these sizes, with a
smallest entry of $\mathbf w_k$ that stabilizes at about $0.40$ in
the circle and $0.34$ in the line.

\section{Conclusion}
\label{sec:conclusion}

This paper studies how tariffs propagate in industries in which firms compete
simultaneously in multiple markets and production decisions are linked across
destinations through firms' costs. Representing market participation as a
bipartite firm--market network makes explicit two channels of transmission,
within-market strategic interaction and cross-market cost linkages, so that a
tariff on a single foreign firm--market link affects quantities well beyond the
targeted link. Under linear demand and quadratic costs, the inverse of the
interaction matrix maps link-specific tariff changes into equilibrium quantity
responses, and propagation centrality summarizes the gross responses generated
by each link. Propagation depends on how connections are organized and not
only on their number. In more connected networks, gross propagation rises but
the net effect on total output falls, as the responses of links far from the
taxed one increasingly offset the expansion of its rivals and of the taxed
firm's other markets. The magnitude of propagation is nonetheless not
sufficient to evaluate trade policy: a tariff generates a signed set of
quantity adjustments that affect consumer surplus, home-firm profits, and
tariff revenue differently, and the link with the largest propagation need
not have the largest welfare effect. As long as tariffs keep every link
active, global welfare is a concave quadratic function of tariffs, which
characterizes welfare-maximizing tariffs and the conditions under which free
trade is optimal. That a positive tariff can raise global welfare reflects
second-best reallocation of production under imperfect competition and should
not be read as a general argument for protection.

At the country level, the same mechanism shapes strategic tariff choices. As
long as every link stays active, each country's best response is linear in the
other countries' tariffs, so the first-order conditions of all countries form
a linear system, whose solution is the natural candidate for a Nash
equilibrium. A sufficient condition, evaluated at this candidate alone, rules
out every unilateral deviation, including subsidies and deviations that drive
foreign firms out of some markets. Equilibrium tariffs differ substantially across topologies, and
they are lower where the taxed foreign firms supply many markets. With common
demand and cost parameters, the condition holds in the complete and star
networks of every size, and closed-form tariffs show that, as the network grows, tariffs
vanish in the complete network but converge to a positive limit in the star.
The network thus shapes not only how a tariff shock spreads, but also the
incentives that determine tariffs in the first place, and these national
incentives need not coincide with global efficiency.

The framework has clear limits, which suggest directions for future work. The
linear structure relies on linear demand and quadratic costs; the cross-market
mechanism only requires marginal costs that depend on total output, but with
nonlinear demand, more general convex costs, or capacity constraints the
response to a tariff would have to be characterized locally. The participation
network is exogenous, whereas under fixed or sunk entry costs tariffs would
interact with entry and exit and shape the network through which later shocks
propagate. The policy instruments are per-unit tariffs in a static game;
export and production subsidies, ad valorem tariffs, and sequential
retaliation would enrich the strategic analysis. The sufficient condition for
Nash equilibrium applies to any network and parameter values, but outside the
complete and star networks it has to be checked case by case, as we do for
circle and line networks of up to fifty countries. Finally, the analysis is partial equilibrium and
uses benchmark topologies to isolate density, hubs, path length, and cycles.
Applying the framework to an observed firm--destination network with
calibrated demand and cost parameters would make it possible to quantify the
direct and indirect effects of tariffs in a specific industry.

{\setstretch{1.0}
\section*{Acknowledgements}

We thank Juan Carlos Bárcena, Aitor Ciarreta, Federico Valenciano, and the
participants at the BiNoMa 2026 Workshop and the NSE 2026 and ASSET 2026
conferences for valuable comments.

\noindent\textbf{Funding.} This work was supported by MCIN/AEI/10.13039/501100011033
and ``ERDF A way of making Europe'' [grant number PID2023-147817NB-I00]; and
the Basque Government, Department of Education [Consolidated Research Group
IT2061-26]. The funding sources had no involvement in the conduct of the
research, the preparation of the article, or the decision to submit it for
publication.

\section*{Declaration of competing interest}

The authors declare that they have no known competing financial interests or
personal relationships that could have appeared to influence the work reported
in this paper.

\section*{\raggedright Declaration of generative AI and AI-assisted\\ technologies in the manuscript preparation process}

During the preparation of this work the authors used Claude (Anthropic) to
improve the language and LaTeX formatting of the manuscript and to check
calculations. After using this tool, the authors reviewed and edited the
content as needed and take full responsibility for the content of the
published article.\par}


{\setstretch{1.0}

}

\appendix
\section*{Appendix: Proofs}
\renewcommand{\theequation}{A.\arabic{equation}}
\setcounter{equation}{0}
\makeatletter
\renewcommand\paragraph{\@startsection{paragraph}{4}{\z@}%
  {2ex \@plus .5ex \@minus .2ex}{-1em}{\normalfont\normalsize\bfseries}}
\makeatother

\paragraph{Proof of Lemma \ref{lem:decomposition}.}

\noindent Define the incidence matrices $R\in\mathbb R^{g\times m}$ and
$S\in\mathbb R^{g\times n}$, whose rows correspond to the links
$(i,k)\in\mathcal G$ and whose columns correspond to markets and firms,
respectively:
\begin{equation}
R_{(i,k),\ell} =
\begin{cases}
1 & \text{if } \ell=k,\\
0 & \text{otherwise},
\end{cases}
\qquad
S_{(i,k),j} =
\begin{cases}
1 & \text{if } j=i,\\
0 & \text{otherwise}.
\end{cases}
\label{eq:R_S}
\end{equation}
Thus $R$ identifies the market of each link and $S$ its firm. Let $B$ and $C$
be the diagonal matrices with entries $B_{kk}=\beta_k$ and $C_{ii}=c_i$, and let
$\Omega$ be the $g\times g$ diagonal matrix with entries
$\Omega_{(i,k),(i,k)}=\beta_k$. For any two links $(i,k),(j,\ell)\in\mathcal G$,
\[
(RBR^\top)_{(i,k),(j,\ell)} =
\begin{cases}
\beta_k & \text{if } k=\ell,\\
0 & \text{otherwise},
\end{cases}
\qquad
(SCS^\top)_{(i,k),(j,\ell)} =
\begin{cases}
c_i & \text{if } i=j,\\
0 & \text{otherwise},
\end{cases}
\]
so $RBR^\top$ collects the interactions between links that share a market and
$SCS^\top$ those between links that share a firm. Comparing these entries with
those of $D$ in \eqref{eq:interaction} gives
\begin{equation}
D=\Omega+RBR^\top+2SCS^\top.
\label{eq:D_decomposition}
\end{equation}
As $\Omega$, $B$, and $C$ are diagonal, the three matrices on the right-hand
side are symmetric, and so is $D$.

\noindent For positive definiteness, let $\mathbf x\in\mathbb R^g$ be nonzero.
By \eqref{eq:D_decomposition},
\[
\mathbf x^\top D\mathbf x
=
\sum_{(i,k)\in\mathcal G} \beta_k x_{(i,k)}^2
+
\sum_{k\in\Mset} \beta_k(R^\top\mathbf x)_k^2
+
2\sum_{i\in\Fset} c_i(S^\top\mathbf x)_i^2 .
\]
As $\beta_k>0$ and $c_i>0$ for all $k$ and $i$, the last two sums are
nonnegative and the first is strictly positive, because
$\mathbf x\neq\mathbf 0$. Hence $\mathbf x^\top D\mathbf x>0$. Therefore, $D$ is symmetric positive definite.

\qedblack

\paragraph{Proof of Proposition \ref{prop:equilibrium}.}

\noindent Consider the quadratic program \eqref{eq:quadratic_program}, with
objective
\[
\Phi(\mathbf q;\bm{\tau}) = (\boldsymbol\alpha-\bm{\tau})^\top\mathbf q - \frac{1}{2}\mathbf q^\top D\mathbf q .
\]
By Lemma~\ref{lem:decomposition}, $D$ is symmetric positive definite, so
$\Phi(\cdot\,;\bm{\tau})$ is strictly concave and
$\Phi(\mathbf q;\bm{\tau})\to-\infty$ as $\|\mathbf q\|\to\infty$. As the
feasible set $\mathbb R_+^g$ is nonempty, closed, and convex, the program has a
unique maximizer. Its Kuhn--Tucker conditions are the conditions
\eqref{eq:lcp}, which, as shown in Section~\ref{sec:equilibrium},
characterize the Cournot equilibrium. Hence, for every $\bm{\tau}$, the
Cournot game has a unique equilibrium $\mathbf q^*$, the maximizer of
\eqref{eq:quadratic_program}.

\noindent Suppose that $\mathcal A=\mathcal A(\bm{\tau})$ is nonempty, and let
$\mathbf q_{\mathcal A}^*$, $\boldsymbol\alpha_{\mathcal A}$, and
$\bm{\tau}_{\mathcal A}$ denote the subvectors indexed by $\mathcal A$. As
$q^*_{ik}=0$ on inactive links and $q^*_{ik}>0$ on active ones, the
complementarity conditions in \eqref{eq:lcp} give
$D_{\mathcal A}\mathbf q_{\mathcal A}^* = \boldsymbol\alpha_{\mathcal A} - \bm{\tau}_{\mathcal A}$.
Every principal submatrix of a symmetric positive definite matrix is
symmetric positive definite, so $D_{\mathcal A}$ is invertible and
$\mathbf q_{\mathcal A}^* = D_{\mathcal A}^{-1} ( \boldsymbol\alpha_{\mathcal A} - \bm{\tau}_{\mathcal A} )$,
which is \eqref{eq:active_equilibrium}. In an interior equilibrium,
$\mathcal A=\mathcal G$ and $D_{\mathcal A}=D$, which gives
\eqref{eq:equilibrium}.

\qedblack

\paragraph{Proof of Proposition \ref{prop:C_disp}.}

\noindent Let $P$ be the permutation matrix of an automorphism of the
interaction network that maps link $(i,k)$ into link $(j,\ell)$, so that
$PDP^\top=D$ and $P\mathbf e_{(i,k)}=\mathbf e_{(j,\ell)}$. By
Lemma~\ref{lem:decomposition}, $D$ is invertible, and taking inverses gives
$PD^{-1}P^\top=D^{-1}$, that is, $PD^{-1}=D^{-1}P$. Hence
\[
D^{-1}\mathbf e_{(j,\ell)}
=
D^{-1}P\mathbf e_{(i,k)}
=
PD^{-1}\mathbf e_{(i,k)},
\]
so the column of $D^{-1}$ associated with $(j,\ell)$ is a permutation of the
column associated with $(i,k)$. Propagation centrality is the sum of the
absolute values of the entries of that column, which does not change under a
permutation, so
$\mathcal C_{(i,k)}(\mathcal G) = \mathcal C_{(j,\ell)}(\mathcal G)$. If any
two links are structurally equivalent, this argument applies to every pair of
links, so propagation centrality is the same on all links and
$\mathcal C_{\mathrm{disp}}(\mathcal G)=0$.

\qedblack

\paragraph{Proof of Proposition \ref{prop:circle}.}

\noindent In $C_n$ the links are $(i,i)$ and $(i,i+1)$, with indices modulo
$n$. Link $(i,i)$ shares its firm with $(i,i+1)$ and its market with
$(i-1,i)$, and link $(i,i+1)$ shares its firm with $(i,i)$ and its market with
$(i+1,i+1)$. Every link therefore has exactly two neighbors in the
interaction network, one that shares its market (weight $\beta$) and one that
shares its firm (weight $2c$). Moving from any link alternately to the neighbor that shares
its firm and to the one that shares its market visits all $2n$ links before
returning to the starting one, so the interaction network is a single cycle
through all links. As the number of links on the cycle is even, we can label
them alternately $+$ and $-$ along the cycle, so that any two neighboring links
carry opposite labels.

\noindent Let $\Sigma$ be the diagonal matrix with entry $+1$ on links
labeled $+$ and $-1$ on links labeled $-$. As $E$ has nonzero entries only
between neighboring links, $\Sigma E\Sigma=-E$. Then, as $D=2(\beta+c)I+E$,
\[
\widetilde D:=\Sigma D\Sigma=2(\beta+c)I-E,
\qquad
D^{-1}=\Sigma\widetilde D^{-1}\Sigma .
\]
All entries of $E$ are nonnegative and every row of $E$ sums to $\beta+2c$,
so $\rho(E)=\beta+2c<2(\beta+c)$. Hence the Neumann series
\[
\widetilde D^{-1}=\sum_{r=0}^{\infty}\frac{E^r}{[2(\beta+c)]^{r+1}}
\]
converges and, as all entries of every power $E^r$ are nonnegative, so are
all entries of $\widetilde D^{-1}$. Therefore
$|(D^{-1})_{(j,\ell),(i,k)}|=(\widetilde D^{-1})_{(j,\ell),(i,k)}$ for all
pairs of links and, by the symmetry of $\widetilde D^{-1}$,
\[
\mathcal C_{(i,k)}(C_n)
=\sum_{(j,\ell)\in\mathcal G}(\widetilde D^{-1})_{(j,\ell),(i,k)}
=\mathbf e_{(i,k)}^\top\widetilde D^{-1}\mathbf 1 .
\]
As $\widetilde D\,\mathbf 1=\bigl(2(\beta+c)-(\beta+2c)\bigr)\mathbf 1=\beta\,\mathbf 1$,
we have $\widetilde D^{-1}\mathbf 1=\mathbf 1/\beta$, so
$\mathcal C_{(i,k)}(C_n)=1/\beta$ for every link, and the statements on
$\mathcal C_{\max}$, $\mathcal C_{\text{avg}}$, and $\mathcal C_{\text{disp}}$
follow.

\qedblack

\paragraph{Proof of Proposition \ref{prop:net_response}.}

\noindent In an interior equilibrium,
$\partial\mathbf q^*/\partial\tau_{(i,k)}=-D^{-1}\mathbf e_{(i,k)}$ by
\eqref{eq:visual_propagation}, so, as $D^{-1}$ is symmetric,
$\nu_{(i,k)}=-\mathbf 1^\top D^{-1}\mathbf e_{(i,k)}=-(D^{-1}\mathbf 1)_{(i,k)}$.

\noindent Let $d_k$ denote the number of firms supplying market $k$ and $d_i$
the number of markets supplied by firm $i$. By \eqref{eq:interaction}, row
$(i,k)$ of $D$ has diagonal entry $2(\beta_k+c_i)$, entries $\beta_k$ on the
$d_k-1$ other links of market $k$, and entries $2c_i$ on the $d_i-1$ other
links of firm $i$, so it sums to
$2\beta_k+2c_i+\beta_k(d_k-1)+2c_i(d_i-1)=\beta_k(d_k+1)+2c_id_i$. If all rows
sum to the same value $r$, then $D\mathbf 1=r\mathbf 1$, hence
$D^{-1}\mathbf 1=\mathbf 1/r$ and $\nu_{(i,k)}=-1/r$. Under homogeneous
parameters, $d_k=d_i=n$ in $K_n$, so $r=(n+1)\beta+2nc$, and $d_k=d_i=2$ in
$C_n$, so $r=3\beta+4c$.

\qedblack

\paragraph{Proof of Proposition \ref{prop:welfare_bound}.}

\noindent In an interior equilibrium,
$\partial\mathbf q^*/\partial\tau_{(i,k)}=-D^{-1}\mathbf e_{(i,k)}$ by
\eqref{eq:visual_propagation}. Hence, as
$|g^r_{j\ell}|\le\|\mathbf g^r\|_\infty$ for every link $(j,\ell)$,
\[
\left|
(\mathbf g^r)^\top
\frac{\partial\mathbf q^*}{\partial\tau_{(i,k)}}
\right|
=
\Bigl|
\sum_{(j,\ell)\in\mathcal G}
g^r_{j\ell}\,
(D^{-1})_{(j,\ell),(i,k)}
\Bigr|
\leq
\|\mathbf g^r\|_\infty
\sum_{(j,\ell)\in\mathcal G}
\bigl|
(D^{-1})_{(j,\ell),(i,k)}
\bigr|
=
\|\mathbf g^r\|_\infty\,\mathcal C_{(i,k)}(\mathcal G),
\]
where the last equality is the definition \eqref{eq:propagation_centrality}.
The same argument with $\mathbf g$ in place of $\mathbf g^r$ gives the bound
for global welfare.

\qedblack

\paragraph{Proof of Lemma \ref{lem:global_quadratic}.}

\noindent By Proposition~\ref{prop:equilibrium},
\[
\mathcal T^I
=
\left\{
\bm{\tau}^F\in\mathbb R^{g_F}:
D^{-1}(\avec-H\bm{\tau}^F)>\mathbf 0
\right\},
\]
with the inequality holding entry by entry, and
$\qvec^*(\bm{\tau}^F)=D^{-1}(\avec-H\bm{\tau}^F)$ on $\mathcal T^I$. As
$\mathcal T^I$ is defined by finitely many strict linear inequalities, it is
open and convex.

\noindent With the incidence matrices $R$ and $S$ of the proof of
Lemma~\ref{lem:decomposition}, $R^\top\qvec$ and $S^\top\qvec$ are the vectors
of market supplies $Q_{Mk}$ and firm outputs $Q_{Fi}$. Hence, by
\eqref{inv:dem} and \eqref{c:i},
\begin{align*}
\sum_{k\in\Mset}\int_0^{Q_{Mk}}P_k(x)\,dx
&=
\sum_{k\in\Mset}\Bigl(\alpha_kQ_{Mk}-\frac{\beta_k}{2}Q_{Mk}^2\Bigr)
=
\avec^\top\qvec-\frac12\qvec^\top RBR^\top\qvec,\\
\sum_{i\in\Fset}C_i(Q_{Fi})
&=
\sum_{i\in\Fset}c_iQ_{Fi}^2
=
\qvec^\top SCS^\top\qvec,
\end{align*}
and \eqref{eq:global_welfare_reduced} becomes
\[
W(\qvec)=\avec^\top\qvec-\frac12\qvec^\top M\qvec,
\qquad
M:=RBR^\top+2SCS^\top .
\]
Substituting $\qvec^*(\bm{\tau}^F)$ and using the symmetry of $D^{-1}$
(Lemma~\ref{lem:decomposition}) gives
\[
W^*(\bm{\tau}^F)
=
\avec^\top D^{-1}
(\avec-H\bm{\tau}^F)
-
\frac12
(\avec-H\bm{\tau}^F)^\top
D^{-1}MD^{-1}
(\avec-H\bm{\tau}^F),
\]
and collecting terms in $\bm{\tau}^F$ yields
\eqref{eq:global_quadratic_representation} with
\begin{align*}
a &= \avec^\top D^{-1}\avec - \frac12 \avec^\top D^{-1}MD^{-1}\avec,\\
\mathbf b &= H^\top ( D^{-1}MD^{-1}\avec - D^{-1}\avec ),\\
\Xi &= H^\top D^{-1}MD^{-1}H.
\end{align*}

\noindent It remains to show that $\Xi$ is symmetric positive semidefinite.
As $B$ and $C$ are diagonal with positive entries, $RBR^\top$ and $SCS^\top$,
and hence $M$, are symmetric positive semidefinite. Thus $\Xi$ is symmetric
and, for every $\mathbf x\in\mathbb R^{g_F}$,
$\mathbf x^\top\Xi\mathbf x=(D^{-1}H\mathbf x)^\top M(D^{-1}H\mathbf x)\geq 0$,
so the Hessian $-\Xi$ of $W^*$ is negative semidefinite and $W^*$ is concave
on $\mathcal T^I$. Finally, let $[R\;S]\in\mathbb R^{g\times(m+n)}$ be
the matrix whose first $m$ columns are those of $R$ and whose last $n$ columns
are those of $S$. Then $M=[R\;S]\,\mathrm{diag}(B,2C)\,[R\;S]^\top$, so
$\operatorname{rank}(\Xi)\leq\operatorname{rank}(M)\leq\operatorname{rank}([R\;S])$.
As every link belongs to exactly one market and one firm,
$R\mathbf 1_m=S\mathbf 1_n=\mathbf 1_g$, where $\mathbf 1_d$ denotes the
vector of ones of dimension $d$, so the $m+n$ columns of $[R\;S]$ are
linearly dependent and $\operatorname{rank}(\Xi)\leq n+m-1=2n-1$, as $m=n$. In
particular, $\Xi$ is singular whenever $g_F>2n-1$.

\qedblack

\paragraph{Proof of Proposition \ref{prop:efficient_tariff}.}

\noindent By Lemma~\ref{lem:global_quadratic}, $W^*$ is a concave quadratic
function on the open and convex set $\mathcal T^I$, with gradient
$\nabla_{\bm{\tau}^F}W^*(\bm{\tau}^F) = \mathbf b-\Xi\bm{\tau}^F$. A differentiable concave
function on an open convex set attains its maximum at a point if and only if
its gradient vanishes at that point, so
$\bm{\tau}^{F*}\in\mathcal T^I$ maximizes global welfare over $\mathcal T^I$ if
and only if $\Xi\bm{\tau}^{F*}=\mathbf b$. If free trade is interior, the
condition at $\bm{\tau}^{F*}=\mathbf 0$ is $\mathbf b=\mathbf 0$.

\qedblack

\paragraph{Proof of Proposition \ref{prop:free_trade}.}

\noindent We first derive \eqref{eq:b_closed_form}. By the proof of
Lemma~\ref{lem:global_quadratic},
$W(\qvec)=\avec^\top\qvec-\tfrac12\qvec^\top M\qvec$, so
$\mathbf g=\nabla_{\qvec}W=\avec-M\qvec$. For every
$\bm\tau^F\in\mathcal T^I$, $D\qvec^*=\avec-H\bm\tau^F$, and hence
\[
\mathbf g
=
D\qvec^*+H\bm\tau^F-M\qvec^*
=
\Omega\qvec^*+H\bm\tau^F,
\]
because $D-M=\Omega$ by \eqref{eq:D_decomposition}. The entry of $\mathbf g$
on link $(j,\ell)$ is thus $\beta_\ell q^*_{j\ell}+\tau_{(j,\ell)}$, which by
\eqref{foc:i} is price minus marginal cost on that link. As
$\partial\qvec^*/\partial\bm\tau^F=-D^{-1}H$ and $W$ does not depend directly
on tariffs,
$\nabla_{\bm\tau^F}W^*(\bm\tau^F) = -H^\top D^{-1}\bigl(\Omega\,\qvec^*(\bm\tau^F)+H\bm\tau^F\bigr)$.
At $\bm\tau^F=\mathbf 0$ this gives
$\mathbf b=-H^\top D^{-1}\Omega\,\qvec^*(\mathbf 0)$, which is
\eqref{eq:b_closed_form} because
$\partial q^*_{j\ell}/\partial\tau_{(i,k)}=-(D^{-1})_{(j,\ell),(i,k)}$ and
$D^{-1}$ is symmetric.

\noindent We now prove the claim. By Lemma~\ref{lem:global_quadratic},
$W^*(\bm\tau^F)-W^*(\mathbf 0)=\mathbf b^\top\bm\tau^F-\tfrac12(\bm\tau^F)^\top\Xi\bm\tau^F$
for every $\bm\tau^F\in\mathcal T^I$. If $\mathbf b\le\mathbf 0$ and $\bm\tau^F\ge\mathbf 0$, then
$\mathbf b^\top\bm\tau^F\le0$ and, as $\Xi$ is positive semidefinite, the
difference is nonpositive, so free trade is optimal. Conversely, suppose that
$b_{(i,k)}>0$ for some foreign link $(i,k)$, and let $\mathbf u$ be the unit
vector of $\mathbb R^{g_F}$ with a $1$ in the position of $(i,k)$. As
$\mathcal T^I$ is open and contains $\mathbf 0$, for small $\varepsilon>0$ the
vector $\varepsilon\mathbf u$ is a nonnegative interior tariff vector, and
$W^*(\varepsilon\mathbf u)-W^*(\mathbf 0)=\varepsilon b_{(i,k)}-\tfrac12\varepsilon^2\Xi_{(i,k),(i,k)}>0$
for $\varepsilon$ small enough, so free trade is not optimal.

\qedblack

\paragraph{Proof of Lemma \ref{lem:country_quadratic}.}

\noindent Fix $\bm{\tau}_{-k}$ and let
$\qvec_k^0(\bm{\tau}_{-k}) := D^{-1} \bigl( \avec - \sum_{\ell\neq k}H_\ell\bm{\tau}_\ell \bigr)$.
By Proposition~\ref{prop:equilibrium},
\[
\mathcal T_k^I(\bm{\tau}_{-k})
=
\bigl\{
\bm{\tau}_k\in\mathbb R^{n_k}:
\qvec_k^0(\bm{\tau}_{-k})-D^{-1}H_k\bm{\tau}_k>\mathbf 0
\bigr\},
\]
with the inequality holding entry by entry, and
$\qvec^*(\bm{\tau}_k;\bm{\tau}_{-k}) = \qvec_k^0(\bm{\tau}_{-k}) - D^{-1}H_k\bm{\tau}_k$
on this set. The set is defined by finitely many strict linear inequalities
in $\bm{\tau}_k$, so it is open and convex, and equilibrium quantities are
affine in $\bm{\tau}_k$ on it.

\noindent We next write country $k$'s welfare as a quadratic function of
$\qvec$. Let $\mathbf r_\ell$ be the column corresponding to market
$\ell$ in the incidence matrix $R$, and $\mathbf s_i$ the column corresponding
to firm $i$ in the incidence matrix $S$, both defined in the proof of
Lemma~\ref{lem:decomposition}, so that $Q_{M\ell} = \mathbf r_\ell^\top\qvec$ and
$Q_{Fi} = \mathbf s_i^\top\qvec$. By \eqref{eq:country_welfare},
$W_k(\qvec,\bm{\tau}) = CS_k(Q_{Mk}) + \pi_k(\qvec,\bm{\tau}) + \bm{\tau}_k^\top H_k^\top\qvec$,
where $CS_k(Q_{Mk}) = \frac12\beta_k (\mathbf r_k^\top\qvec)^2$ and
\[
\pi_k(\qvec,\bm{\tau})
=
\sum_{\ell:(k,\ell)\in\mathcal G}
\bigl(
\alpha_\ell
-
\beta_\ell\mathbf r_\ell^\top\qvec
-
\tau_{(k,\ell)}
\bigr)
\mathbf e_{(k,\ell)}^\top\qvec
-
c_k(\mathbf s_k^\top\qvec)^2.
\]
The tariffs $\tau_{(k,\ell)}$ on country $k$'s firm in foreign markets are
chosen by other countries and are therefore fixed for country $k$. Hence
\[
W_k(\qvec,\bm{\tau})
=
\boldsymbol{\eta}_k^\top\qvec
-
\frac12\qvec^\top B_k\qvec
+
\bm{\tau}_k^\top H_k^\top\qvec,
\]
where the vector $\boldsymbol\eta_k$ and the matrix $B_k$ are
\begin{align*}
\boldsymbol{\eta}_k(\bm{\tau}_{-k})
&=
\sum_{\ell:(k,\ell)\in\mathcal G}
(\alpha_\ell-\tau_{(k,\ell)})\,
\mathbf e_{(k,\ell)},\\
B_k
&=
-\beta_k\mathbf r_k\mathbf r_k^\top
+
\sum_{\ell:(k,\ell)\in\mathcal G}
\beta_\ell
(
\mathbf r_\ell\mathbf e_{(k,\ell)}^\top
+
\mathbf e_{(k,\ell)}\mathbf r_\ell^\top
)
+
2c_k\mathbf s_k\mathbf s_k^\top .
\end{align*}
Each of the three terms of $B_k$ is a symmetric matrix, so $B_k$ is
symmetric. Substituting
$\qvec = \qvec_k^0 - D^{-1}H_k\bm{\tau}_k$ and collecting terms in
$\bm{\tau}_k$ yields \eqref{eq:country_quadratic_representation} with
\begin{align*}
a_k(\bm{\tau}_{-k})
&=
\boldsymbol{\eta}_k^\top\qvec_k^0
-
\frac12
(\qvec_k^0)^\top B_k\qvec_k^0,\\
\mathbf b_k(\bm{\tau}_{-k})
&=
H_k^\top\qvec_k^0
-
H_k^\top D^{-1}\boldsymbol{\eta}_k
+
H_k^\top D^{-1}B_k\qvec_k^0,\\
\Lambda_k
&=
H_k^\top D^{-1}B_kD^{-1}H_k + 2H_k^\top D^{-1}H_k,
\end{align*}
where $\qvec_k^0$ and $\boldsymbol\eta_k$ depend on $\bm\tau_{-k}$. As $D$,
$B_k$, and $H_k$ do not depend on tariffs, neither does $\Lambda_k$.

\noindent It remains to show that $\Lambda_k$ is symmetric positive definite
when $n_k>0$. Let $G_k:=D^{-1}H_k$. As $D$ is symmetric,
$H_k^\top D^{-1}H_k = G_k^\top D G_k$, so
$\Lambda_k = G_k^\top(B_k+2D)G_k$, which is symmetric. The columns of $H_k$
are distinct unit vectors and $D$ is invertible, so the columns of $G_k$ are
linearly independent and $G_k\mathbf y\neq\mathbf 0$ for every nonzero
$\mathbf y\in\mathbb R^{n_k}$. It therefore suffices to show that $B_k+2D$ is
positive definite.

\noindent Let $\mathbf x\in\mathbb R^g$ be nonzero, with entries $x_{i\ell}$,
and let $X_\ell=\sum_{i:(i,\ell)\in\mathcal G}x_{i\ell}$ and
$Y_i=\sum_{\ell:(i,\ell)\in\mathcal G}x_{i\ell}$. For each market $\ell$, let
$z_\ell=x_{k\ell}$ if $(k,\ell)\in\mathcal G$ and $z_\ell=0$ otherwise. Using
\eqref{eq:D_decomposition} and the definition of $B_k$, and collecting terms
market by market,
\begin{align*}
\mathbf x^\top(B_k+2D)\mathbf x
={}&
\sum_{\ell\neq k}\beta_\ell
\Bigl(
2\sum_{i:(i,\ell)\in\mathcal G}x_{i\ell}^2
+2X_\ell^2+2X_\ell z_\ell
\Bigr)
\\
&+
\beta_k
\Bigl(
2\sum_{i:(i,k)\in\mathcal G}x_{ik}^2
+X_k^2+2X_kz_k
\Bigr)
+4\sum_{i\in\Fset}c_iY_i^2
+2c_kY_k^2.
\end{align*}
For every market $\ell\neq k$,
\[
2\sum_{i:(i,\ell)\in\mathcal G}x_{i\ell}^2
+2X_\ell^2+2X_\ell z_\ell
=
\Bigl(
\sum_{i:(i,\ell)\in\mathcal G}x_{i\ell}^2-z_\ell^2
\Bigr)
+\sum_{i:(i,\ell)\in\mathcal G}x_{i\ell}^2
+X_\ell^2+(X_\ell+z_\ell)^2,
\]
and, for market $k$,
\[
2\sum_{i:(i,k)\in\mathcal G}x_{ik}^2
+X_k^2+2X_kz_k
=
\Bigl(
\sum_{i:(i,k)\in\mathcal G}x_{ik}^2-z_k^2
\Bigr)
+\sum_{i:(i,k)\in\mathcal G}x_{ik}^2
+(X_k+z_k)^2.
\]
In both cases the first term is nonnegative, because $z_\ell$ is either one of
the $x_{i\ell}$ or zero. As $\beta_\ell>0$ and $c_i>0$,
\[
\mathbf x^\top(B_k+2D)\mathbf x
\geq
\sum_{\ell\in\Mset}
\beta_\ell
\sum_{i:(i,\ell)\in\mathcal G}x_{i\ell}^2
>0 .
\]
Hence $B_k+2D$ is positive definite, and, for every nonzero
$\mathbf y\in\mathbb R^{n_k}$,
$\mathbf y^\top\Lambda_k\mathbf y = (G_k\mathbf y)^\top(B_k+2D)(G_k\mathbf y) >0$.
The Hessian of $W_k^*(\cdot\,;\bm{\tau}_{-k})$ is $-\Lambda_k$, which is
negative definite, so $W_k^*$ is strictly concave in $\bm{\tau}_k$ on
$\mathcal T_k^I(\bm{\tau}_{-k})$.

\qedblack

\paragraph{Proof of Proposition \ref{prop:nash_characterization}.}

\noindent\emph{Step 1 (best responses).} Fix $\bm{\tau}_{-k}$, with $n_k>0$. By
Lemma~\ref{lem:country_quadratic}, $W_k^*(\cdot\,;\bm{\tau}_{-k})$ is a strictly
concave quadratic function on the open and convex set
$\mathcal T_k^I(\bm{\tau}_{-k})$, with gradient
$\mathbf b_k(\bm{\tau}_{-k}) - \Lambda_k\bm{\tau}_k$. Hence
$\bm{\tau}_k\in\mathcal T_k^I(\bm{\tau}_{-k})$ maximizes country $k$'s welfare
over $\mathcal T_k^I(\bm{\tau}_{-k})$ if and only if
$\Lambda_k\bm{\tau}_k = \mathbf b_k(\bm{\tau}_{-k})$, and such a maximizer is
unique.

\noindent\emph{Step 2 (the linear system).} In the expression for
$\mathbf b_k(\bm{\tau}_{-k})$ in the proof of
Lemma~\ref{lem:country_quadratic}, the matrices $D$, $B_k$, and $H_k$ do not
depend on tariffs, $\qvec_k^0(\bm{\tau}_{-k})$ is affine in $\bm{\tau}_{-k}$,
and so is $\boldsymbol{\eta}_k(\bm{\tau}_{-k})$, because each tariff
$\tau_{(k,\ell)}$ in it is set by country $\ell\neq k$ on firm $k$. Hence
$\mathbf b_k(\bm{\tau}_{-k})$ is affine in $\bm{\tau}_{-k}$: there exist a
vector $\mathbf d_k\in\mathbb R^{n_k}$ and matrices
$A_{k\ell}\in\mathbb R^{n_k\times n_\ell}$ such that
$\mathbf b_k(\bm{\tau}_{-k}) = \mathbf d_k + \sum_{\ell\neq k} A_{k\ell}\bm{\tau}_\ell$,
and the condition of Step~1 becomes
$\Lambda_k\bm{\tau}_k - \sum_{\ell\neq k} A_{k\ell}\bm{\tau}_\ell = \mathbf d_k$.
Stacking these conditions across countries, with
$\mathbf d=(\mathbf d_1,\dots,\mathbf d_n)$ and
\[
L
=
\begin{pmatrix}
\Lambda_1 & -A_{12} & \cdots & -A_{1n}\\
-A_{21} & \Lambda_2 & \cdots & -A_{2n}\\
\vdots & \vdots & \ddots & \vdots\\
-A_{n1} & -A_{n2} & \cdots & \Lambda_n
\end{pmatrix}
\in\mathbb R^{g_F\times g_F},
\]
gives $L\bm\tau^F=\mathbf d$ if and only if
$\Lambda_k\bm\tau_k=\mathbf b_k(\bm\tau_{-k})$ for every country $k$ with
$n_k>0$. As $L$ and $\mathbf d$ are built from $D$, $B_k$, $H_k$, and
$\avec$, they depend only on the demand and cost parameters and on the
network.

\noindent\emph{Step 3 (interior local Nash equilibria).} Let $\bm\tau^F$ be
interior, so that $\bm\tau_k\in\mathcal T_k^I(\bm\tau_{-k})$ for every $k$.
If $\bm\tau^F$ is a local Nash equilibrium of $\Gamma$, each $\bm\tau_k$ is a
local maximizer of $W_k^*(\cdot\,;\bm\tau_{-k})$ at a point of the open set
$\mathcal T_k^I(\bm\tau_{-k})$, on which this function is the quadratic
\eqref{eq:country_quadratic_representation}. Its gradient therefore vanishes,
$\Lambda_k\bm\tau_k=\mathbf b_k(\bm\tau_{-k})$, and $L\bm\tau^F=\mathbf d$ by
Step~2. Conversely, if $L\bm\tau^F=\mathbf d$, then, by Steps~1 and~2, each
$\bm\tau_k$ maximizes $W_k^*(\cdot\,;\bm\tau_{-k})$ over
$\mathcal T_k^I(\bm\tau_{-k})$, which is an open neighborhood of $\bm\tau_k$,
so $\bm\tau^F$ is a local Nash equilibrium. As every Nash equilibrium is a
local Nash equilibrium, every interior Nash equilibrium solves
$L\bm\tau^F=\mathbf d$.

\noindent\emph{Step 4 (nonsingular $L$).} If $L$ is nonsingular,
$L^{-1}\mathbf d$ is the only solution of $L\bm\tau^F=\mathbf d$, so, by
Step~3, it is the only possible interior local Nash equilibrium, and it is
one if and only if it is interior.

\qedblack

\paragraph{Proof of Proposition \ref{prop:nash_certificate}.}

\noindent Fix a country $k$ with $n_k>0$, and write
$\widehat{\bm\tau}^{\,F_k}=H_k\widehat{\bm\tau}_k$ for the vector that
coincides with $\widehat{\bm\tau}$ on $\mathcal G_k^F$ and is zero
elsewhere. For a set of links $\mathcal S$, let $D_{\mathcal S,:}$ denote the
rows of $D$ indexed by $\mathcal S$, and let $\mathbf x_{\mathcal S}$ denote
the entries of a vector $\mathbf x$ indexed by $\mathcal S$. From the
representation of country $k$'s welfare in the proof of
Lemma~\ref{lem:country_quadratic},
$\mathbf g^k=\boldsymbol\eta_k-B_k\widehat\qvec+\widehat{\bm\tau}^{\,F_k}$, so
that $\mathbf w_k=\widehat\qvec+D^{-1}\mathbf z_k$, where
\[
\mathbf z_k
=
-\mathbf g^k
=
B_k\widehat\qvec-\boldsymbol\eta_k-\widehat{\bm\tau}^{\,F_k}.
\]
Writing $\widehat Q_{M\ell}$ and $\widehat Q_{Fi}$ for the market and firm
totals at $\widehat\qvec$, and setting $\widehat\tau_{(k,k)}=0$, the entry of
$\mathbf z_k$ on a link $(i,\ell)\in\mathcal G$ is
\begin{align*}
z_{k,(i,\ell)}
={}&
\mathbb 1_{\{\ell=k\}}\bigl(-\beta_k\widehat Q_{Mk}-\widehat\tau_{(i,k)}\bigr)
+\mathbb 1_{\{(k,\ell)\in\mathcal G\}}\,\beta_\ell\,\widehat q_{k\ell}\\
&+\mathbb 1_{\{i=k\}}\bigl(\beta_\ell\widehat Q_{M\ell}+2c_k\widehat Q_{Fk}
-\alpha_\ell+\widehat\tau_{(k,\ell)}\bigr),
\end{align*}
where $\mathbb 1_{\{\cdot\}}$ equals $1$ if the condition in braces holds and
$0$ otherwise. Thus $\mathbf z_k$ is zero outside market $k$ and the markets
served by firm~$k$.

\noindent By \eqref{eq:marginal_country_welfare}, for every
$(i,k)\in\mathcal G_k^F$,
\[
\frac{\partial W_k^*}{\partial\tau_{(i,k)}}(\widehat{\bm\tau})
=
\widehat q_{ik}+\mathbf e_{(i,k)}^\top D^{-1}\mathbf z_k
=
w_{k,(i,k)}.
\]
By Steps~1 and~2 of the proof of
Proposition~\ref{prop:nash_characterization}, the condition
$L\widehat{\bm\tau}^F=\mathbf d$ states that the gradient of
$W_k^*(\cdot\,;\widehat{\bm\tau}_{-k})$ vanishes at $\widehat{\bm\tau}_k$.
Hence $\mathbf w_k$ is zero on $\mathcal G_k^F$, as stated in the text
before the proposition.

\noindent We now describe the outcome of an arbitrary unilateral deviation
by country $k$, including one that deactivates links. Let
$\bm\tau_k'\in\mathbb R^{n_k}$, let $\bm\tau'$ be the full tariff vector
with $\bm\tau_k'$ in place of $\widehat{\bm\tau}_k$, and let $\qvec'$ be
the induced equilibrium quantities, which solve \eqref{eq:lcp} at
$\bm\tau'$. As $\bm\tau'$ and $\widehat{\bm\tau}$ coincide on
$\mathcal U_k$, the vector $\qvec'$ belongs to the convex set
\[
\mathcal R_k
=
\bigl\{\qvec\ge\mathbf 0:
D_{\mathcal U_k,:}\qvec\ge(\avec-\widehat{\bm\tau})_{\mathcal U_k}\bigr\}.
\]
Complementarity in \eqref{eq:lcp} gives
$\qvec'^\top D\qvec'=(\avec-\bm\tau')^\top\qvec'$. As
$H_k\bm\tau_k'=\bm\tau'-\widehat{\bm\tau}+\widehat{\bm\tau}^{\,F_k}$,
country $k$'s tariff revenue is
\[
(\bm\tau_k')^\top H_k^\top\qvec'
=
\avec^\top\qvec'-\qvec'^\top D\qvec'
-(\widehat{\bm\tau}-\widehat{\bm\tau}^{\,F_k})^\top\qvec' .
\]
Substituting into the representation of $W_k$, and using
$\avec-\widehat{\bm\tau}=D\widehat\qvec$, we obtain
$W_k(\qvec',\bm\tau')=F_k(\qvec')$, where
\[
F_k(\qvec)
=
\mathbf v_k^\top\qvec-\frac12\qvec^\top(B_k+2D)\qvec,
\qquad
\mathbf v_k
=
\boldsymbol\eta_k+D\widehat\qvec+\widehat{\bm\tau}^{\,F_k}.
\]
The same identity holds with $\bm\tau_k'=\widehat{\bm\tau}_k$, so
country $k$'s welfare at the candidate is $F_k(\widehat\qvec)$. It
therefore suffices to show that $\widehat\qvec$ is the unique maximizer
of $F_k$ over $\mathcal R_k$.

\noindent Suppose that $\mathbf w_k\ge\mathbf 0$, and let
$\boldsymbol\mu_k=(\mathbf w_k)_{\mathcal U_k}\ge\mathbf 0$. Then
\[
\nabla F_k(\widehat\qvec)
=
\mathbf v_k-(B_k+2D)\widehat\qvec
=
-D\widehat\qvec-\mathbf z_k
=
-D\mathbf w_k
=
-D_{\mathcal U_k,:}^\top\boldsymbol\mu_k,
\]
where the last equality uses the symmetry of $D$ and the fact that
$\mathbf w_k$ is zero on $\mathcal G_k^F$. Thus $\boldsymbol\mu_k$ are the
Lagrange multipliers of the constraints
$D_{\mathcal U_k,:}\qvec\ge(\avec-\widehat{\bm\tau})_{\mathcal U_k}$ at $\widehat\qvec$. For any $\qvec\in\mathcal R_k$, let
$\Delta\qvec=\qvec-\widehat\qvec$. As
$D_{\mathcal U_k,:}\widehat\qvec=(\avec-\widehat{\bm\tau})_{\mathcal U_k}$,
we have $D_{\mathcal U_k,:}\Delta\qvec\ge\mathbf 0$, and the exact quadratic
expansion of $F_k$ gives
\[
F_k(\qvec)-F_k(\widehat\qvec)
=
-\boldsymbol\mu_k^\top D_{\mathcal U_k,:}\Delta\qvec
-\frac12\Delta\qvec^\top(B_k+2D)\Delta\qvec .
\]
The first term is nonpositive, and the second is strictly negative whenever
$\Delta\qvec\neq\mathbf 0$, because $B_k+2D$ is positive definite (proof of
Lemma~\ref{lem:country_quadratic}). Hence $\widehat\qvec$ is the unique
maximizer of $F_k$ over $\mathcal R_k$, and no unilateral deviation of
country $k$ increases its welfare.

\noindent Moreover, a deviation $\bm\tau_k'$ that attains the same welfare
must induce $\widehat\qvec$. As $\widehat\qvec>\mathbf 0$, complementarity
then requires $D\widehat\qvec=\avec-\bm\tau'$, so $\bm\tau'=\widehat{\bm\tau}$
and $\bm\tau_k'=\widehat{\bm\tau}_k$. This proves (i) and (ii). For (iii),
$\widehat{\bm\tau}^F$ is feasible in the restricted game, which allows only a
subset of the deviations in $\Gamma$.
\qedblack

\paragraph{Proof of Proposition \ref{prop:nash_size}.}

\noindent Write $\hat c=c/\beta$. Replacing $(\beta,c)$ by $(1,\hat c)$ multiplies
$D$ by $1/\beta$. Given $\alpha$ and $\hat c$, the solutions of
$L\bm\tau^F=\mathbf d$ therefore do not depend on $\beta$, and the quantities
$\widehat\qvec$ and the vectors $\mathbf w_k$ are multiplied by the positive
factor $\beta$. All signs thus depend only on $n$ and $\hat c$, and we set
$\beta=1$, restoring $\beta$ only in the limits. By
Proposition~\ref{prop:nash_characterization}, a uniform profile with tariff
$\tau$ solves $L\bm\tau^F=\mathbf d$ if and only if, for every country $k$ with
$n_k>0$, the entries of $\mathbf w_k$ on $\mathcal G_k^F$ vanish (see the proof
of Proposition~\ref{prop:nash_certificate}). In both networks, all
countries that set tariffs occupy the same position: in the complete network
each country imports from all other firms, and in the star network the
countries that set tariffs are those whose home firm is not the hub, each of
which imports only from the hub firm and has a home firm that sells only
domestically. Renaming these countries,
together with their firms and markets, leaves the network and any uniform
profile unchanged and can carry any foreign link to any other, so the
conditions of all countries on all their foreign links reduce to the
same equation. A uniform profile therefore solves $L\bm\tau^F=\mathbf d$ if
and only if the entry of $\mathbf w_k$ on one foreign link of one country
vanishes. By
Proposition~\ref{prop:nash_certificate}, part~(i) follows if, in addition,
$\widehat\qvec>\mathbf 0$, $\mathbf w_k\ge\mathbf 0$ for every such $k$, and
$\tau>0$. We consider each network in turn.

\noindent\emph{Complete network.} Fix country $k$. Relabelings of the other
$n-1$ countries leave $\mathcal G$, $\widehat{\bm\tau}$, $\widehat\qvec$, and
$\mathbf z_k$ unchanged and commute with $D$, so $\mathbf w_k$ is constant on
five classes of links: $A=\{(k,k)\}$, $B=\{(k,\ell)\}$,
$F=\{(i,k)\}=\mathcal G_k^F$, $C=\{(i,i)\}$, and $E=\{(i,\ell)\}$, with
$i,\ell\neq k$ and $i\neq\ell$ (class $E$ is empty when $n=2$). On vectors that
are constant on these classes, $D$ acts through the matrix
\[
\begin{pmatrix}
2+2\hat c & 2\hat c(n-1) & n-1 & 0 & 0\\
2\hat c & 2+2\hat c(n-1) & 0 & 1 & n-2\\
1 & 0 & n+2\hat c & 2\hat c & 2\hat c(n-2)\\
0 & 1 & 2\hat c & 2+2\hat c & (1+2\hat c)(n-2)\\
0 & 1 & 2\hat c & 1+2\hat c & (1+2\hat c)(n-2)+1
\end{pmatrix},
\]
with rows and columns ordered $A,B,F,C,E$, whose entries sum the entries of $D$
over each class. Let $\widehat q_d$ and $\widehat q_f$ denote the domestic and
foreign quantities, and $\widehat Q=\widehat q_d+(n-1)\widehat q_f$. The vector
$\mathbf z_k$ takes the values $\widehat q_d+2\hat c\widehat Q-\alpha$ on $A$,
$\widehat q_f+(1+2\hat c)\widehat Q-\alpha+\tau$ on $B$,
$\widehat q_d-\widehat Q-\tau$ on $F$, and $\widehat q_f$ on $C$ and $E$.
Solving the reduced system, the entry of $\mathbf w_k$ on $F$ is affine in
$\tau$ and vanishes only at
\begin{multline}
\frac{\tau^{K}_n}{\alpha}
=
\bigl(8n^2\hat c^{2}+4n^2\hat c+8n\hat c+3n+3\bigr)\Big/
\bigl(8n^3\hat c^{3}+8n^3\hat c^{2}+2n^3\hat c+8n^2\hat c^{3}\\
{}+32n^2\hat c^{2}+16n^2\hat c+n^2+8n\hat c^{2}+26n\hat c+8n+4\hat c+7\bigr).
\label{eq:tauK}
\end{multline}
Write $\Delta_n$ for the denominator in \eqref{eq:tauK}, and $\mu_A$,
$\mu_B$, $\mu_C$, and $\mu_E$ for the common values of $\mathbf w_k$ on
classes $A$, $B$, $C$, and $E$; on class $F$, $\mathbf w_k$ vanishes. Substituting $\tau=\tau^K_n$ gives
\begin{align*}
\widehat q_d&=\frac{2\alpha\,(2+3n\hat c-\hat c)(n+1+2n\hat c)}{\Delta_n},
&
\widehat q_f&=\frac{\alpha\,(1+2n\hat c)\bigl(n+1+2\hat c(n-1)\bigr)}{\Delta_n},\\
\mu_A&=\frac{2\alpha\,(4n^2\hat c^2+2n^2\hat c+3n\hat c+\hat c+n+1)}{\Delta_n},
&
\mu_B&=\frac{2\alpha\,(2n^2\hat c^2+n^2\hat c+2n\hat c+\hat c+1)}{\Delta_n},\\
\mu_C&=\frac{2\alpha\,(6n^2\hat c^2+3n^2\hat c+7n\hat c+2n+3)}{\Delta_n},
&
\mu_E&=\frac{\alpha\,(4n^2\hat c^2+2n^2\hat c+6n\hat c+n+3)}{\Delta_n}.
\end{align*}
All polynomials involved have positive coefficients, except the factors
$2+3n\hat c-\hat c$ and $n+1+2\hat c(n-1)$, which are positive for $n\ge1$.
Hence $\tau^K_n>0$, $\widehat\qvec>\mathbf 0$, and $\mathbf w_k\ge\mathbf 0$
for every $n\ge2$ and $\hat c>0$. The smallest of these multipliers is $\mu_B$,
and $n\mu_B\to\alpha/(\beta+2c)$ as $n\to\infty$, in the original units, so the margin by which
the condition holds shrinks as $1/n$. For part~(ii), the numerator in
\eqref{eq:tauK} is $4\hat c(2\hat c+1)n^2+O(n)$ and $\Delta_n$ is
$2\hat c(2\hat c+1)^2n^3+O(n^2)$, so $n\tau^K_n\to2\alpha/(2\hat c+1)
=2\alpha\beta/(\beta+2c)$ as $n\to\infty$.

\noindent\emph{Star network.} Let $s$ denote the hub firm, whose home country
has no foreign firm in its market and sets no tariffs, and fix a country
$k\neq s$. Relabelings of the other countries whose home firm is not the hub
leave everything unchanged, so
$\mathbf w_k$ is constant on the classes $A=\{(k,k)\}$,
$F=\{(s,k)\}=\mathcal G_k^F$, $J=\{(s,s)\}$, $B=\{(s,\ell)\}$, and
$C=\{(\ell,\ell)\}$, with $\ell\notin\{s,k\}$, on which $D$ acts through
\[
\begin{pmatrix}
2+2\hat c & 1 & 0 & 0 & 0\\
1 & 2+2\hat c & 2\hat c & 2\hat c(n-2) & 0\\
0 & 2\hat c & 2+2\hat c & 2\hat c(n-2) & 0\\
0 & 2\hat c & 2\hat c & 2+2\hat c(n-2) & 1\\
0 & 0 & 0 & 1 & 2+2\hat c
\end{pmatrix}.
\]
Let $\widehat q_l$, $\widehat q_h$, and $\widehat q_x$ denote the quantities on
the domestic links of non-hub firms, on the hub's domestic link, and on the
hub's exports. The vector $\mathbf z_k$ equals
$(1+2\hat c)\widehat q_l-\alpha$ on $A$, $-\widehat q_x-\tau$ on $F$, and zero
elsewhere. Solving the reduced system, the entry of $\mathbf w_k$ on $F$ is
affine in $\tau$, with slope proportional to $(3+4n\hat c)\Theta_n\neq0$,
where
\[
\Theta_n=16\hat c^{3}(2n^2-n+1)+32n^2\hat c^{2}+48n\hat c^{2}+12\hat c^{2}
+60n\hat c+30\hat c+27,
\]
and it vanishes only at
\begin{equation}
\frac{\tau^{S}_n}{\alpha}
=
\frac{8n^2\hat c^{2}+2n\hat c\,(4\hat c^{2}+4\hat c+9)+8\hat c^{3}+18\hat c^{2}+12\hat c+9}
{(1+\hat c)\,\Theta_n}.
\label{eq:tauS}
\end{equation}
Substituting $\tau=\tau^S_n$ gives, with
$\Psi_n=4\hat c^2(2n^2-n+1)+14n\hat c+\hat c+6$,
\begin{align*}
\widehat q_l&=\frac{2\alpha\Psi_n}{\Theta_n},
\qquad
\widehat q_x=\frac{\alpha(1+2\hat c)\bigl(3+4\hat c(n-1)\bigr)}{\Theta_n},\\
\widehat q_h&=\frac{\alpha\bigl(16\hat c^3n(n+1)+24n^2\hat c^2+52n\hat c^2+16\hat c^2+54n\hat c+36\hat c+27\bigr)}{2(1+\hat c)\Theta_n},\\
\mu_A&=\frac{\alpha(1+2\hat c)\Psi_n}{(1+\hat c)\Theta_n},
\qquad
\mu_B=\frac{\alpha(1+2\hat c)(3+4n\hat c)}{\Theta_n},\\
\mu_J&=\frac{\alpha\bigl(16\hat c^3(n^2+n+1)+24n^2\hat c^2+52n\hat c^2+36\hat c^2+54n\hat c+42\hat c+27\bigr)}{2(1+\hat c)\Theta_n},\\
\mu_C&=\frac{2\alpha\bigl(4\hat c^3(2n^2-n+1)+8n^2\hat c^2+10n\hat c^2+3\hat c^2+14n\hat c+6\hat c+6\bigr)}{(1+\hat c)\Theta_n}.
\end{align*}
As $2n^2-n+1>0$, every term is positive, so $\tau^S_n>0$,
$\widehat\qvec>\mathbf 0$, and $\mathbf w_k\ge\mathbf 0$ for every $n\ge3$ and
$\hat c>0$; at the calibration of Table~\ref{tab:nash_size}, the smallest
multiplier is $\mu_B$, with $n\mu_B\to\alpha(\beta+2c)/[8c(\beta+c)]$ as
$n\to\infty$. For part~(iii), the numerator in \eqref{eq:tauS} is
$8\hat c^2n^2+O(n)$ and $(1+\hat c)\Theta_n=32\hat c^2(1+\hat c)^2n^2+O(n)$, so
$\tau^S_n\to\alpha/[4(1+\hat c)^2]=\alpha\beta^2/[4(\beta+c)^2]$ as $n\to\infty$.
\qedblack

\end{document}